\documentclass[11pt, oneside]{article}   	
\usepackage{jheppub}
\usepackage{amsmath}
\usepackage{amssymb}
\usepackage{amsfonts}
\usepackage{amsthm}
\usepackage{amsbsy}
\usepackage{array}
\usepackage{mathtools}
\usepackage[usenames,dvipsnames]{xcolor}
\usepackage{subcaption}
\usepackage{dsdshorthand}
\usepackage{graphicx}
\usepackage[vcentermath]{youngtab}
\usepackage[percent]{overpic}

\def\bpm{\begin{pmatrix}}
\def\epm{\end{pmatrix}}

\newcommand\scalemath[2]{\scalebox{#1}{\mbox{\ensuremath{\displaystyle #2}}}}

\newcommand\wL{\mathbf{L}}

\renewcommand\vol{\mathop{\mathrm{vol}}}

\makeatletter
\def\@fpheader{\ }
\makeatother

\title{Conformal Collider Bounds for Interacting CFTs}
\author{Cyuan-Han Chang, Clay C\'{o}rdova}
\affiliation{Leinweber Institute for Theoretical Physics, University of Chicago, Chicago, Illinois 60637, USA}
\emailAdd{cchang10@uchicago.edu}
\emailAdd{clayc@uchicago.edu}

\date{}
\abstract{We study constraints on general conformal field theories (CFTs) in $d=3$ and $d=4$ from the average null energy condition (ANEC) and its higher-spin generalization. In particular, we address the question of whether the Hofman-Maldacena conformal collider bounds on the stress tensor OPE coefficients $\lambda_{TTT}$, saturated by free theories, can be strengthened for interacting CFTs. By imposing the ANEC and the spin-4 ANEC in states created by linear combinations of the stress tensor $T$ and the leading spin-4 operator $\mathcal{O}_4$, we derive universal analytic and numerical bounds on $\lambda_{TTT}$ as functions of the leading spin-4 twist $\tau_4$ and OPE coefficients $\lambda_{TT\mathcal{O}_4}$. For interacting CFTs, whose leading spin-4 data differ from the free theory values, our bounds are stronger than the Hofman-Maldacena bounds. For example, the allowed region for $a/c$ in 4d CFTs shrinks as $\tau_4$ and $\lambda_{TT\mathcal{O}_4}$ increase. Our method also gives analytic upper bounds on the $\lambda_{TT\mathcal{O}}$ coefficients of an arbitrary spin-4 operator $\mathcal{O}$, and on the sum of $\lambda_{TT\mathcal{O}}^2$ over all spin-4 operators. Additionally, we show that the spin-4 ANEC allows us to derive universal lower bounds on the $\lambda_{\mathcal{O}_4\mathcal{O}_4\mathcal{O}_4}$ OPE coefficients for the leading spin-4 operator.}

\begin{document}

\maketitle
\pagenumbering{roman}
\setcounter{page}{2}
\newpage
\pagenumbering{arabic}
\setcounter{page}{1}

\section{Introduction} 

The average null energy condition (ANEC) is the statement that the integral of the stress tensor $T$ along a null line,
\be\label{eq:ANEC_def_CFT}
\cE = \int dx^{+}T_{++}(x^+,x^{-}=0,\vec x_{\perp}=\vec 0),
\ee
is a positive operator. We will refer to $\cE$ as the ANEC operator. In this paper, we study the applications of the ANEC and its higher-spin generalization to non-perturbative 3d and 4d conformal field theories (CFTs).

The ANEC was proven for general interacting quantum field theories using two different methods, one based on causality \cite{Hartman:2016lgu} and one based on monotonicity of relative entropy \cite{Faulkner:2016mzt}. In CFTs, the ANEC leads to numerous interesting constraints. The classic example is the set of conformal collider bounds on the stress tensor OPE coefficients from Hofman and Maldacena \cite{Hofman:2008ar}, which comes from imposing the ANEC in states created by the stress tensor. In 4d CFTs, this implies that the ratio of the $a$ and $c$ conformal anomaly coefficients must obey
\be\label{eq:aoverc_HMbound}
\frac{1}{3} \leq \frac{a}{c} \leq \frac{31}{18},
\ee
and there are analogous bounds in other dimensions \cite{Buchel:2009sk, Camanho:2009vw, deBoer:2009pn, Cordova:2019wns}, including for the parity-odd $\l_{TTT}$ coefficients in 3d \cite{Chowdhury:2017vel} (see also \cite{Hartman:2015lfa, Li:2015itl, Komargodski:2016gci, Hartman:2016dxc, Hofman:2016awc}).

Beyond the $\l_{TTT}$ coefficients, imposing the ANEC in more general states can also give bounds on scaling dimensions \cite{Cordova:2017dhq, Manenti:2019kbl} and other types of OPE coefficients \cite{Cordova:2017zej}. It is also an important tool for studying holographic CFTs \cite{Hofman:2009ug, Belin:2019mnx, Kologlu:2019bco, Belin:2020lsr, Caron-Huot:2020adz, Caron-Huot:2021enk, Chang:2023szz}. The ANEC operator is a special case of more general continuous families of nonlocal operators called light-ray operators \cite{Kravchuk:2018htv}, which provide the analytic continuation in spin of CFT data \cite{Caron-Huot:2017vep, Simmons-Duffin:2017nub}. More recently, constraints have been derived from imposing the positivity of multiple ANEC operators \cite{Mecaj:2025ecl, Mecaj:2026kji, Belin:2026wkc, Ricci:2026kst}. The ANEC also constrains the renormalization group flow, and implies the $c$- and $a$-theorems \cite{Hartman:2023qdn, Hartman:2023ccw, Hartman:2024xkw, Hartman:2026nqa}. An analogous positivity condition has been argued to hold even in non-relativistic CFTs \cite{Chang:2026pok}.

By a conformal transformation, the ANEC operator \eqref{eq:ANEC_def_CFT} can be mapped to the energy flow operator that measures the energy flux through a point on the celestial sphere at future null infinity \cite{Sterman:1975xv, Korchemsky:1997sy}. Its matrix elements are called energy correlators, which are important collider observables that are at the center of many recent developments at the interface of formal theory and collider physics (see \cite{Moult:2025nhu} for a review).

In this paper, we revisit the original ANEC bounds on OPE coefficients such as \eqref{eq:aoverc_HMbound}. A common feature of these bounds is that they are saturated by free theories, and their saturation forces the existence of higher-spin currents \cite{Zhiboedov:2013opa, Meltzer:2018tnm}. In 3d, the ANEC bounds for parity-violating theories are saturated by large-$N$ Chern-Simons matter theories \cite{Chowdhury:2017vel}. This raises a natural question: can one obtain stronger conformal collider bounds for genuinely interacting CFTs? 

To answer this question more sharply, we need some quantitative measure for the interaction strength of the CFT. In this work, we will consider the leading spin-$4$ operator $\cO_4$ and its twist $\tau_4=\De_4-4$. When $\tau_4$ is at the unitarity bound $d-2$, $\cO_4$ becomes a higher-spin current and the theory is free \cite{Maldacena:2011jn, Alba:2013yda,Alba:2015upa}, and thus we can view $\tau_4-(d-2)$ as a proxy for the strength of the interaction. One can gain some intuition from considering $\cN=4$ SYM at large $N$. In the weak coupling limit, $\tau_4$ is close to the unitarity bound, while in the strong coupling limit, $\tau_4$ approaches the double-trace value $2(d-2)$, which is far from the unitarity bound. We can then ask, for example, if there exists a more refined $\frac{a}{c}$ bound where the upper and lower bounds in \eqref{eq:aoverc_HMbound} are replaced with functions of $\tau_4$.

Another motivation for seeking a stronger bound on $\frac{a}{c}$ comes from studying the landscape of 4d $\cN=1$ SCFTs. In \cite{Cho:2024civ}, the authors computed the values of $\frac{a}{c}$ for a large set of 4d $\cN=1$ SCFTs, and observed that they lie between $0.7228$ and $1.2100$, which are not close to saturating the Hofman-Maldacena bounds for 4d $\cN=1$ SCFTs, $\frac{1}{2}\leq \frac{a}{c}\leq \frac{3}{2}$. One might wonder if this observation can be explained by a more refined bound in a higher-dimensional parameter space, in which some of those theories are close to the boundary.

A closely related ingredient of our analysis is the higher-spin ANEC. It was shown in \cite{Hartman:2016lgu} that the ANEC can be generalized to the so-called higher-spin ANEC, where the stress tensor in \eqref{eq:ANEC_def_CFT} is replaced with a local operator of higher even spin on the leading Regge trajectory. For example, the spin-$4$ ANEC is the statement that the spin-4 ANEC operator $\cE_4$ defined by
\be\label{eq:spin4ANEC_def}
\cE_4 = \int dx^{+}\cO_{4;++++}(x^+,0)
\ee
is a positive operator, where $\cO_4$ is the leading spin-$4$ local operator. Compared to the ANEC, constraints on CFTs from the higher-spin ANEC have been much less explored. For our purposes, it is natural to include the spin-$4$ ANEC in our constraints since the matrix elements of $\cE_4$ depend explicitly on $\tau_4$.

Concretely, we impose the ANEC and the spin-$4$ ANEC in states created by general linear combinations of the stress tensor $T$ and the leading spin-$4$ operator $\cO_4$. This system was first considered in \cite{Meltzer:2018tnm}, where it was used to argue that saturation of the ANEC in the state $|T\>$ implies that either $\tau_4=d-2$ or all the $\l_{TT\cO_4}$ OPE coefficients vanish. Consequently, the unphysical $\l_{TT\cO_4}=0$ solution, in which all the interference terms between $|T\>$ and $|\cO_4\>$ vanish, will prevent us from getting a stronger bound from the ANEC and the higher-spin ANEC even if $\tau_4$ is above the unitarity bound. This suggests that the desired refinement of the conformal collider bounds should involve both $\tau_4$ and the $\l_{TT\cO_4}$ coefficients.

Indeed, we will show that one can obtain more refined conformal collider bounds, both analytically and numerically, where the constants in \eqref{eq:aoverc_HMbound} are replaced by functions of $\tau_4$ and of the $\l_{TT\cO_4}$ coefficients. Moreover, for $\tau_4 > d-2$ and $\l_{TT\cO_4} \neq 0$ for at least one tensor structure, one gets bounds that are stronger than the original Hofman-Maldacena bounds. More generally, we will use the ANEC and spin-$4$ ANEC to carve out the allowed region in the $(\frac{\l_{TTT}}{c_T},\frac{\l_{TT\cO_4}}{\sqrt{c_T}},\tau_4)$-space for both 3d CFTs and 4d CFTs.

Our analysis also leads to bounds on spin-4 operators other than the leading one, since the ANEC constraints apply to any spin-4 operator. We find that for special polarizations of $\cO_4$, the matrix element $\<\cO_4|\cE|\cO_4\>$ is completely fixed by the Ward identities. This gives analytic upper bounds on $\frac{\l_{TT\cO_4}}{\sqrt{c_T}}$ for a generic spin-4 operator $\cO_4$, which generalize the bounds on $\l_{TT\phi}$ for scalar operators found in \cite{Cordova:2017zej}. Furthermore, for the special polarizations, the interference terms $\<\cO_4|\cE|\cO_4'\>$ between two spin-4 operators vanish, and thus we can extend our bound to the sum of $\frac{\l_{TT\cO_4}^2}{c_T}$ over all spin-4 operators of the theory. For holographic CFTs, bounds of this type can be interpreted as species bounds in AdS \cite{Belin:2026wkc}.

As an application, we test our 3d bounds against the 3d Ising CFT, for which the $\l_{TTT}$ and $\l_{TT\cO_4}$ coefficients are now available from the conformal bootstrap \cite{Chang:2024whx, Chang:2026rut}. We find that the 3d Ising CFT point is close to the boundary of the allowed region in the $\frac{\l_{TT\cO_4}}{\sqrt{c_T}}$ space.

Interestingly, we can also derive universal \textit{lower} bounds on the $\l_{\cO_4\cO_4\cO_4}$ OPE coefficients. The main idea is that the $\<T\cO_4\cO_4\>$ three-point function appears as an off-diagonal interference term when imposing the spin-$4$ ANEC. Since it cannot vanish due to the Ward identity, the diagonal entry $\<\cO_4\cO_4\cO_4\>$ must be large enough in order for the spin-$4$ ANEC matrix to be positive semidefinite.  In this way, the spin-$4$ ANEC, whose proof already assumes that $\cO_4$ is an isolated operator, allows us to circumvent the general bootstrap lore that one cannot obtain lower bounds on OPE coefficients without additional gap assumptions that isolate the operator.

This paper is organized as follows. In section \ref{sec:setup}, we describe the computation of one-point functions of the ANEC and spin-$4$ ANEC operators in general spinning states, and explain how to rewrite their positivity constraints as semidefinite programs. In section \ref{sec:bounds_3d}, we present our bounds for both parity-preserving and parity-violating 3d CFTs, and compare our bounds with the 3d Ising CFT. In section \ref{sec:bounds_4d}, we present the bounds for 4d CFTs. We conclude in section \ref{sec:discussion} and discuss future directions. Appendix \ref{app:ancillary} describes the ancillary file attached to this paper, appendix \ref{app:Moredetails} contains further details of our calculation, and in appendix \ref{app:Comparisons_4D_withSDP} we compare the analytic bounds on $\l_{TT\cO_4}$ in 4d with the exact region allowed by the ANEC computed numerically.

\section{Setup}\label{sec:setup}
In this section, we set up our notation and explain how we impose the ANEC and spin-4 ANEC. First, a null-integrated operator in a CFT can be written as a conformally-invariant integral called the light transform \cite{Kravchuk:2018htv}. For a local operator $\cO$ with quantum numbers $(\De,J)$, its light transform is defined as
\be
\wL[\cO](x,z) = \int d\a\, (-\a)^{-\De-J}\cO\p{x-\frac{z}{\a},z},
\ee
where $x$ is the initial point of the null integral, and $z$ is the null direction. Here, we have used the index-free notation where we contract the indices of $\cO$ with a null vector $z$,
\be
\cO(x,z) \equiv  \cO^{\mu_1\ldots\mu_J}z_{\mu_1}\ldots z_{\mu_J},\quad z^2=0.
\ee

In the embedding space \cite{Costa:2011mg}, the light transform becomes
\be\label{eq:lighttransform_embedding}
\wL[\cO](X,Z) = \int d\a\, \cO(Z-\a X,-X).
\ee
We can move the initial point of the light transform to past null infinity by choosing $X_0 = -(0,0,\frac{1}{2},\frac{1}{2},\vec 0), Z_0 = (1,0,0,0,\vec 0)$, and we have
\be
\wL[\cO](X_0,Z_0) = \int dx^+ \cO_{+\ldots +}(x^+,x^-=0,\vec 0).
\ee
Therefore, $\wL[T](X_0,Z_0)$ gives the ANEC operator \eqref{eq:ANEC_def_CFT}, and similarly $\wL[\cO_4](X_0,Z_0)$ gives the spin-4 ANEC operator \eqref{eq:spin4ANEC_def}. For our purposes, it is more convenient to consider $\wL[\cO](\oo,z)$, where the initial point is at spatial infinity and the null integral runs along future null infinity in the direction of $z$. For a primary operator $\cO$, its light transform starting at $x=\oo$ obeys
\be\label{eq:P_on_light_transform}
[P^\mu,\wL[\cO](\oo,z)] = 0,
\ee
and thus $\wL[\cO](\oo,z)$ is diagonal in momentum space.

The ANEC is the statement that $\wL[T]$ is a positive operator, and the spin-4 ANEC says that $\wL[\cO_4]$ is also positive, where $\cO_4$ is the leading spin-4 operator.\footnote{Unlike $T$, there is no canonical normalization for $\cO_4$, and one can always multiply it by a minus sign without changing its two-point function. So, as explained in \cite{Hartman:2016lgu}, the more precise statement of the spin-$4$ ANEC is that $\l_{XX\cO_4}\wL[\cO_4]$ is positive for any operator $X$. In other words, the expectation values of $\wL[\cO_4]$ in all states have the same sign. In this paper, we always assume the normalization is chosen such that $\wL[\cO_4]$ is positive.} Imposing positivity of the expectation values of $\wL[T]$ and $\wL[\cO_4]$ in arbitrary linear combinations of states created by $T$ and $\cO_4$, one gets
\be\label{eq:FullSystem}
&\bpm 
\<T|\wL[T]|T\> && \<T|\wL[T]| \cO_4\> \\
\<\cO_4|\wL[T]|T\> && \<\cO_4|\wL[T]| \cO_4\> 
\epm \succeq 0, \nn \\
&\bpm
\<T|\wL[\cO_4]|T\> && \<T|\wL[\cO_4]| \cO_4\> \\
\<\cO_4|\wL[\cO_4]|T\> && \<\cO_4|\wL[\cO_4]| \cO_4\> 
\epm \succeq 0.
\ee

To obtain bounds on the OPE coefficients from \eqref{eq:FullSystem}, we start with the position-space three-point function $\<\cO_1(x_1) \cO_3(x_3) \cO_2(x_2)\>$, where $\cO_i$ is either the stress tensor $T$ or the leading spin-4 operator $\cO_4$. Then, we perform the light transform to turn $\cO_3$ into the ANEC or spin-4 ANEC operator. Since $\wL[\cO](\oo,z)$ is diagonal in momentum space, it is convenient to place the ANEC or spin-4 ANEC operator at spatial infinity and additionally perform a Fourier transform. This gives an expression for $\<\cO_1(p)|\wL[\cO_3](\oo,z_3)|\cO_2(p)\>$, which carries implicit indices from the Lorentz irreps of $\cO_1$ and $\cO_2$. Finally, we turn this expression into a matrix by picking a basis for each irrep. In the end, \eqref{eq:FullSystem} should give two positive semidefinite matrices whose entries are linear combinations of the OPE coefficients involving $T$ and $\cO_4$. Our goal is to obtain bounds on the $\l_{TTT}$ and $\l_{TT\cO_4}$ OPE coefficients as functions of the leading spin-4 twist $\tau_4$.

Even though this calculation is conceptually straightforward, in practice it becomes quite complicated due to the large number of tensor structures in, e.g., $\<\cO_4 T \cO_4\>$. The goal of this section is to describe how to do this computation systematically.

\subsection{Three-point functions and review of ANEC bounds}\label{sec:3pt_functions}

Let us first review the three-point structures of $\<TTT\>$ and $\<TT\cO_4\>$ in 3d and 4d CFTs, as well as their conformal collider bounds. The conformally-invariant structures for $\<TTT\>$ in general dimensions were found in \cite{Osborn:1993cr, Erdmenger:1996yc}, and the parity-odd structure in 3d was considered in \cite{Giombi:2011rz}.

\paragraph{3d CFTs} 
In 3d CFTs, the $\<TTT\>$ three-point function has two parity-even structures and one parity-odd structure,
\be
\<TTT\> &= n_B\<TTT\>_B + n_F \<TTT\>_F + n_{\text{odd}}\<TTT\>_{\text{odd}}.
\ee
Here, $\<TTT\>_B$, $\<TTT\>_F$ are the three-point functions of the free real scalar and free Majorana fermion, respectively. The coefficients $n_B$ and $n_F$ obey the Ward identity
\be\label{eq:TTT_Ward_3d}
n_B+n_F=\frac{c_T}{c_B},
\ee
where $c_B=\frac{3}{32\pi^2}$ is the $c_T$ of the 3d free scalar theory. The normalization for the parity-odd structure can be chosen such that the ANEC implies
\be\label{eq:ANEC_3D_TTT}
n_B n_F \geq n_{\text{odd}}^2.
\ee
In particular, both $n_B$ and $n_F$ must be positive. It is convenient to define
\be
x_{\text{even}} \equiv \frac{n_B-n_F}{c_T/c_B},\quad x_{\text{odd}} \equiv \frac{2n_{\text{odd}}}{c_T/c_B}.
\ee
Then, the ANEC constraint \eqref{eq:ANEC_3D_TTT} can be written as
\be\label{eq:xeven_xodd_ANEC_3d}
x_{\text{even}}^2 + x_{\text{odd}}^2 \leq 1,
\ee
and thus any 3d CFT must lie inside the unit circle on the $(x_{\text{even}},x_{\text{odd}})$-plane.

Similarly, for $\<TT\cO_4\>$ we have
\be\label{eq:TTO4_3d_embedding}
\<TT\cO_4\> =&\frac{\l_{TT\cO_4}^{(1)}V_{3,12}H_{13}H_{23}(V_{1,23}H_{23}+V_{2,31}H_{13}) + \l_{TT\cO_4}^{(2)}H_{13}^2H_{23}^2+\ldots}{X_{12}^{\frac{6-\De_4}{2}}X_{13}^{\frac{4+\De_4}{2}}X_{23}^{\frac{4+\De_4}{2}}} \nn \\
+&\l_{TT\cO_4}^{(\text{odd})}\frac{V_{3,12}^3H_{12}(\e_{13}V_{2,31}-\e_{23}V_{1,23})+\ldots}{X_{12}^{\frac{7-\De_4}{2}}X_{13}^{\frac{5+\De_4}{2}}X_{23}^{\frac{5+\De_4}{2}}},
\ee
where $V_{i,jk}$ and $H_{ij}$ are the standard embedding space structures \cite{Costa:2011mg}, and for parity-odd structures we use $\e_{ij}=X_{ij}\e(X_1,X_2,X_3,Z_i,Z_j)$. The $\ldots$ are other structures whose coefficients can be fixed by imposing conservation of $T$. For our purposes, it is convenient to consider a different choice of tensor structures obtained by additionally applying a $\tau_4$-dependent change of basis,
\be\label{eq:3D_x4_in_lambda}
\scalemath{0.9}{\bpm x_{4B} \\ x_{4F} \epm =
\bpm
\tfrac{
8\sqrt{70}\,\pi^3(\tau_4-1)(7+6\tau_4+\tau_4^2)
}{
(2+\tau_4)(-4+4\tau_4+\tau_4^2)
\G\!\left(2-\frac{\tau_4}{2}\right)
\G\!\left(4+\frac{\tau_4}{2}\right)
}
&
-\tfrac{
16\sqrt{70}\,\pi^3(\tau_4-2)(-1+3\tau_4+\tau_4^2)
}{
(2+\tau_4)(-4+4\tau_4+\tau_4^2)
\G\!\left(2-\frac{\tau_4}{2}\right)
\G\!\left(4+\frac{\tau_4}{2}\right)
}
\\
-\tfrac{
8\sqrt{70}\,\pi^3(-43+36\tau_4^2+12\tau_4^3+\tau_4^4)
}{
(2+\tau_4)(7+\tau_4)(-4+4\tau_4+\tau_4^2)
\G\!\left(2-\frac{\tau_4}{2}\right)
\G\!\left(4+\frac{\tau_4}{2}\right)
}
&
\tfrac{
16\sqrt{70}\,\pi^3(\tau_4-2)(-13+20\tau_4+10\tau_4^2+\tau_4^3)
}{
(2+\tau_4)(7+\tau_4)(-4+4\tau_4+\tau_4^2)
\G\!\left(2-\frac{\tau_4}{2}\right)
\G\!\left(4+\frac{\tau_4}{2}\right)
}
\epm
\bpm\l_{TT\cO_4}^{(1)} \\ \l_{TT\cO_4}^{(2)} \epm.}
\ee
The change of basis is chosen such that for general $\tau_4=\De_4-4$, the parity-even contributions obey
\be
\<T(p)|\wL[\cO_4](\oo,z)|T(p)\>_{\text{even}} = x_{4B}\<T|\wL[\cO_4]|T\>_B + x_{4F} \<T|\wL[\cO_4]|T\>_F,
\ee
where $\<T|\wL[\cO_4]|T\>_B$ and $\<T|\wL[\cO_4]|T\>_F$ are the expressions for $\<T(p)|\wL[\cO_4](\oo,z)|T(p)\>$ in the free real scalar and free Majorana fermion theories, respectively.\footnote{For $\tau_4>1$, the structures are additionally multiplied by a homogeneity factor $(-p^2)^{\frac{\tau_4-1}{2}}(-p\.z)^{1-\tau_4}$. The same is true for the 4d structures for $\tau_4>2$ in \eqref{eq:TTO4_inx_4d} below, where the factor is $(-p^2)^{\frac{\tau_4-2}{2}}(-p\.z)^{2-\tau_4}$.} Therefore, for parity-preserving theories the constraint from the spin-4 ANEC is simply $x_{4B} \geq 0, x_{4F} \geq 0$ \cite{Meltzer:2018tnm}. Similarly, for the parity-odd structure we define
\be
x_{4\text{odd}} = \frac{48\sqrt{70}\pi^3}{\G\p{\frac{9-\tau_4}{2}}\G\p{\frac{9+\tau_4}{2}}}\l_{TT\cO_4}^{(\text{odd})},
\ee
and then the spin-4 ANEC constraint in a general parity-violating theory becomes
\be
(x_{4B}-x_{4F})^2 + x_{4\text{odd}}^2 \leq (x_{4B}+x_{4F})^2.
\ee

\paragraph{4d CFTs} 

In 4d, there are three allowed tensor structures for $\<TTT\>$. They correspond to theories of a free real scalar, a free Dirac fermion, and a free vector,
\be
\<TTT\> = n_B\<TTT\>_B + n_F \<TTT\>_F + n_V\<TTT\>_{V}.
\ee
The Ward identity can be written as
\be\label{eq:TTT_Ward_4d}
\frac{n_B}{120} + \frac{n_F}{20} + \frac{n_V}{10}= c, 
\ee
where $c=\frac{\pi^4}{40}c_T$ is the $c$-anomaly. In this work, we will be particularly interested in the ratio of the $a$- and $c$-anomalies, which is given by
\be\label{eq:aoverc_inTTT}
\frac{a}{c} = \frac{n_B+11n_F+62n_V}{3n_B+18n_F+36n_V}.
\ee
The ANEC implies that $n_B, n_F, n_V \geq 0$, which then leads to the bound on $\frac{a}{c}$ given by \eqref{eq:aoverc_HMbound}. 

For $\<TT\cO_4\>$, we also choose the independent OPE coefficients so that
\be\label{eq:TTO4_inx_4d}
\<T|\wL[\cO_4]|T\> = x_{4B}\<T|\wL[\cO_4]|T\>_B + x_{4F} \<T|\wL[\cO_4]|T\>_F + x_{4V} \<T|\wL[\cO_4]|T\>_V,
\ee
where $\<T|\wL[\cO_4]|T\>_B, \<T|\wL[\cO_4]|T\>_F, \<T|\wL[\cO_4]|T\>_V$ are the expressions for $\<T|\wL[\cO_4]|T\>$ in the free scalar, free Dirac fermion, and free vector theories.  Unlike the 3d case, the three free theories in 4d have different values of $c_T$. Because of this, it is more convenient to define
\be
y_{4B} = \frac{x_{4B}}{\sqrt{120c}},\quad y_{4F} = \frac{x_{4F}}{\sqrt{20c}},\quad y_{4V} = \frac{x_{4V}}{\sqrt{10c}}.
\ee
The extra factors are chosen such that we have $y_{4B}=1$ for the free scalar, $y_{4F}=1$ for the free Dirac fermion, and $y_{4V}=1$ for the free vector. The constraints from the spin-4 ANEC are simply
\be
y_{4B} \geq 0,\quad y_{4F} \geq 0,\quad y_{4V} \geq 0.
\ee

In addition to $\<TTT\>$ and $\<TT\cO_4\>$, the full system \eqref{eq:FullSystem} also involves two other three-point functions, $\<\cO_4 T \cO_4\>$ and $\<\cO_4 \cO_4 \cO_4\>$. They have many more independent structures (see table \ref{tab:3pt_structures}), and so we do not explicitly write them down here. They are given in the ancillary file, which we describe in more detail in appendix \ref{app:ancillary}. Some comments on enumerating these independent structures are in order.

\paragraph{Linear relations in 3d} In $d=3$, the embedding space building blocks satisfy additional linear relations \cite{Costa:2011mg}. For example, for parity-even structures one has
\be\label{eq:3d_H_relation}
-2H_{12}H_{13}H_{23} = (V_1H_{23}+V_2H_{13}+V_3H_{12}+2V_1V_2V_3)^2.
\ee
Consequently, the number of tensor structures in 3d is different from that in general $d$. One way to handle this issue is to consider the $q$-basis introduced in \cite{Kravchuk:2016qvl}. This basis evaluates the three-point function in a conformal frame, and thus removes the redundancies of the embedding space basis. One can then directly impose constraints from permutation and conservation in this basis following \cite{Cuomo:2017wme} and find the independent structures. On the other hand, as we will describe below, it is more convenient to impose the Ward identities and perform the light transform in the embedding space basis. Therefore, in the end we convert the independent $q$-basis structures back to the embedding space.\footnote{To manipulate 3d conformally-invariant structures in the embedding space basis and $q$-basis, we use the \texttt{structures\_3d.m} package given as the ancillary file of \cite{Chang:2024whx}.}

\paragraph{Ward identities} Three-point functions of the form $\<\cO T \cO\>$ obey additional Ward identities. This comes from the fact that one can integrate the stress tensor $T$ to get conformal generators. In particular, one has
\be
-\int_{\Sigma} dS_{\mu} x_{\nu}T^{\mu\nu}=D(\Sigma),\quad -\int_{\Sigma} dS_{\mu}\p{x^{\rho}T^{\nu\mu}-x^{\nu}T^{\rho\mu}} = M^{\nu \rho}(\Sigma),
\ee
where $D(\Sigma)$ and $M^{\nu\rho}(\Sigma)$ are the dilatation and rotation generators on the codimension-$1$ surface $\Sigma$. Choosing $\Sigma$ to be an $S^{d-1}$ surrounding one of the operators, we get
\be\label{eq:Ward_General}
-\int_{\Sigma} dS_{\mu} x_{\nu}\<\cO(\oo,z_1)T^{\mu\nu}(x)\cO(0,z_2)\> &= -\De_{\cO}\<\cO(\oo,z_1) \cO(0,z_2)\>, \nn \\
-\int_{\Sigma} dS_{\mu}x^{[\rho}\<\cO(\oo,z_1)T^{\nu ]\mu}(x)\cO(0,z_2)\> &= z_2^{[\rho}\ptl^{\nu]}_{z_2}\<\cO(\oo,z_1)\cO(0,z_2)\>,
\ee
where for the second equation we antisymmetrize over $\nu$ and $\rho$. For $\<TTT\>$, it turns out that the two identities above are the same, which leads to \eqref{eq:TTT_Ward_3d} in 3d and \eqref{eq:TTT_Ward_4d} in 4d. On the other hand, for $\<\cO_4 T \cO_4\>$ we obtain two independent Ward identities from \eqref{eq:Ward_General}.

Equivalently, one can also impose the Ward identities on the one-point energy correlators (i.e., after doing the light transform and Fourier transform for $\<\cO T \cO\>$). This follows from the fact that the integral of the ANEC operator over the celestial sphere is the momentum generator. More precisely,
\be
2\int D^{d-2}z\, z^{\mu} \wL[T](\oo,z)= P^{\mu},
\ee
where $D^{d-2}z = \frac{2d^d z\de(z^2)\th(z^0)}{\vol\SO(1,1)}$ is the $\SO(d-1,1)$-invariant measure on the projective null cone \cite{Simmons-Duffin:2012juh}. As a result, we have
\be\label{eq:Ward_momentum}
\int D^{d-2}z' (-2z\.z')\<\cO(p)|\wL[T](\oo,z')|\cO(p)\> = (-p\.z) \<\cO(p)|\cO(p)\>,
\ee
which also leads to linear relations on the $\l_{\cO T \cO}$ coefficients. We have explicitly checked that, for $\cO = T,\cO_4$, the relations from \eqref{eq:Ward_momentum} agree with the ones from \eqref{eq:Ward_General}.

The results of this subsection are summarized in table \ref{tab:3pt_structures}, where we give the number of independent structures in $d=3,4$ and the Ward identities for each three-point function. We separately consider the parity-even and parity-odd 3d structures, and only consider parity-even structures in 4d.\footnote{Among the three-point functions considered here, $\<\cO_4\cO_4\cO_4\>$ has 1 allowed parity-odd structure in 4d, and the other three-point functions do not have parity-odd structures.}

\begin{table}[t]
\centering
\begin{tabular}{|c|c|c|c|}
\hline
3-pt function & 3d \#$\text{structures}^{\text{parity}}$ &  4d \#structures  & Ward identities \\
\hline
 $\<TTT\>$ & $2^{+} + 1^{-}$ & 3 & 1 \\
$\<TT\cO_4\>$ & $2^{+} + 1^{-}$ & 3 & 0 \\
$\<\cO_4 T \cO_4\>$ & $9^{+} + 7^{-}$ & 12 & 2 \\
$\<\cO_4 \cO_4 \cO_4\>$ & $9^{+} + 6^{-}$ & 14 & 0 \\
\hline
\end{tabular}
\caption{The number of independent tensor structures in $d=3,4$ (imposing conformal invariance, permutation, and conservation), and the number of Ward identities for the three-point functions appearing in \eqref{eq:FullSystem}. For the 3d structures, we give the number of parity-even and parity-odd structures separately, indicated by their superscripts. For $d=4$ we only consider the parity-even structures.}
\label{tab:3pt_structures}
\end{table}

\subsection{Computation of $\<\cO_1|\wL[\cO_3]|\cO_2\>$}

We now explain how to compute $\<\cO_1(p)|\wL[\cO_3](\oo,z_3)|\cO_2(p)\>$ for general spinning operators. Our strategy is to derive formulas for the light transform and Fourier transform on each general tensor structure. Once we have derived these formulas, the task of computing these integrals can then be turned into simple linear algebra operations.

First, after enumerating the independent structures of $\<\cO_1 \cO_3 \cO_2\>$ in the embedding space, the light transform of each structure can be performed straightforwardly following the method developed in \cite{Kologlu:2019bco}. In particular, to do the light transform in \eqref{eq:lighttransform_embedding}, one first makes the replacement $X_3 \to Z_3 -\a X_3, Z_3 \to -X_3$ and then integrates over $\a$. For parity-even structures, note that $V_{3,12}$ and all the $H_{ij}$'s are invariant under this replacement, and therefore one only has to consider the light transform of structures involving $V_1, V_2$ and $X_{ij}$. This integral was considered in \cite{Kologlu:2019bco}, and the formula is given by\footnote{Here we abuse notation and write $\wL[f(X_3,Z_3)] = \int d\a\, f(Z_3-\a X_3,-X_3)$. Additionally, this formula assumes the causal configuration $(2>1) \approx 3$, where $(a>b)$ means $a$ is in the future lightcone of $b$, and $a \approx b$ means $a$ and $b$ are spacelike separated.}
\be\label{eq:Lint_parityeven}
&\wL\left[\frac{V_{1}^{m_1}V_{2}^{m_2}}{X_{12}^{\frac{\bar{\tau}_1+\bar{\tau}_2-\De_\f}{2}}X_{13}^{\frac{\bar{\tau}_1+\De_\f-\bar \tau_2}{2}}X_{23}^{\frac{\bar \tau_2+\De_\f-\bar \tau_1}{2}}}\right] \nn \\
&=-2\pi i \frac{e^{i\pi\bar \tau_1}2^{1-\De_\f}\G(\De_\f-1)}{\G(\tfrac{\De_\f+\tau'_1-\tau'_2}{2})\G(\tfrac{\De_\f+\tau'_2-\tau'_1}{2})} \frac{(-V_{3})^{1-\De_\f}(-V_{1})^{m_1}(-V_{2})^{m_2}}{X_{13}^{\frac{\bar \tau_1 + 2-\De_\f - \bar \tau_2}{2}}X_{23}^{\frac{\bar \tau_2 + 2-\De_\f - \bar \tau_1}{2}}(-X_{12})^{\frac{\bar \tau_1+\bar \tau_2-2+\De_\f}{2}}} \nn \\
&\times F_2(\De_\f-1,-m_1,-m_2,\tfrac{\De_\f+\tau'_1-\tau'_2}{2},\tfrac{\De_\f+\tau'_2-\tau'_1}{2};-\tfrac{H_{13}}{2V_{1}V_{3}},-\tfrac{H_{23}}{2V_{2}V_{3}}),
\ee
where $\bar \tau_i \equiv \De_i + J_i, \De_\f=\De_3+J_3, \tau'_1=\bar\tau_1-2m_1,\tau'_2=\bar\tau_2-2m_2$, and $F_2$ is the Appell $F_2$ function. Note that the $F_2$ function can always be written as a finite sum since $m_1,m_2$ are nonnegative integers. The parity-odd structures were not considered in \cite{Kologlu:2019bco}, but they can be treated in a similar way, and one just needs an additional formula. We explain the calculation for parity-odd structures in appendix \ref{app:Moredetails}.

After doing the light transform, we move $\wL[\cO_3]$ to spatial infinity by going to the following conformal frame:
\be\label{eq:FT_frame}
X_1&=(1,0,0),\quad X_2=(1,x^2,x^{\mu}),\quad X_3=(0,1,0),\nn \\
Z_1&=(0,0,z_1^{\mu}),\quad Z_2=(0,2x\.z_2,z_2^{\mu}),\quad Z_3=(0,0,z_3^{\mu}),
\ee
where we put $\cO_1$ at the origin and $\cO_2$ at a generic point $x$. After this, we get a sum of monomials of the form\footnote{The $i\e$-prescription is $x^0 \to x^0 + i\e$.}
\be\label{eq:monomial_Peven}
(z_1\.z_2)^{n_{12}}(z_1\.z_3)^{n_{13}}(z_2\.z_3)^{n_{23}}(-x\.z_1)^{m_1}(-x\.z_2)^{m_2}(-x\.z_3)^{m_3}(-x^2)^{\frac{\l}{2}},
\ee
where $m_1+n_{12}+n_{13}=J_1, m_2+n_{12}+n_{23}=J_2, m_3+n_{13}+n_{23}=1-\De_3$, and $\l$ is fixed by dimensional analysis. Here, $1-\De_3$ is the spin of the light-transformed operator $\wL[\cO_3]$, and $J_1,J_2$ are either $2$ or $4$. As a result, $m_1, m_2$, and $n_{ij}$ are nonnegative integers, while $m_3$ is continuous.
 
The Fourier transform of \eqref{eq:monomial_Peven} can be computed by evaluating the convolution of $(-x^2)^{\frac{\l}{2}}$ and $(-x\.z_i)^{m_i}$ recursively (see e.g., \cite{Firat:2023lbp, Mecaj:2025ecl} for examples of such integrals). The result is
\be\label{eq:Fourier_main_eq}
&\int d^dx\, e^{ip\.x} (-x^2)^{\frac{\l}{2}}(-x\.z_1)^{m_1} (-x\.z_2)^{m_2} (-x\.z_3)^{m_3}  \nn \\
&=\frac{2^{1+\l+d+M_{123}}e^{\frac{i\pi}{2}(\l+M_{123})}(-p^2)^{-\frac{\l+d}{2}-M_{123}}\pi^{\frac{d+2}{2}}(-p\. z_1)^{m_1}(-p\. z_2)^{m_2}(-p\. z_3)^{m_3}\th(p)}{\G\left(-\frac{\l}{2}\right)\G\left(1-\frac{\l+d}{2}-M_{123}\right)} \nn \\
&\quad \times H_c\p{-m_1,-m_2,-m_3; 1-\frac{\l}{2}-\frac{d}{2}-M_{123}; \z_{12},\z_{13},\z_{23}},
\ee
where $M_{123}=m_1+m_2+m_3$, and $\z_{ij}$ is defined by
\be\label{eq:zeta_def}
\z_{ij}=\frac{(-p^2)(-2z_i\.z_j)}{(-2p\.z_i)(-2p\.z_j)}.
\ee
The $H_c$ function is Srivastava's triple-hypergeometric function \cite{srivastava1964hypergeometric},
\be\label{eq:Hc_def}
H_c(\a,\b,\g;\de ; x,y,z) = \sum_{m,n,k=0}^{\oo} \frac{(\a)_{m+n}(\b)_{m+k}(\g)_{n+k}}{(\de)_{m+n+k}}\frac{x^m y^n z^k}{m!n!k!}.
\ee
Since $m_1,m_2$ are nonnegative integers for us, the $H_c$ function in \eqref{eq:Fourier_main_eq} is always a finite sum.\footnote{
More explicitly, we have
\be
&H_c\p{-m_1,-m_2,-m_3; 1-\tfrac{\l}{2}-\tfrac{d}{2}-M_{123} ; \z_{12},\z_{13},\z_{23}} \nn \\
&= \sum_{k=0}^{\min(m_1,m_2)}\sum_{n_1=0}^{m_1-k}\sum_{n_2=0}^{m_2-k}\frac{(-m_1)_{k+n_1}(-m_2)_{k+n_2}(-m_3)_{n_1+n_2}}{\p{1-\frac{\l}{2}-\frac{d}{2}-M_{123}}_{n_1+n_2+k}}\frac{\z_{13}^{n_1}\z_{23}^{n_2}\z_{12}^k}{n_1! n_2! k!}.
\ee
}

\subsection{Positive matrices}\label{sec:Positive_matrices}
The final step of the calculation is to turn $\<\cO_1(p,z_1)|\wL[\cO_3](\oo,z_3)|\cO_2(p,z_2)\>$ into a matrix between the Lorentz irreps of the external operators $\cO_1$ and $\cO_2$, where $\cO_1,\cO_2,\cO_3$ are either the stress tensor $T$ or the leading spin-$4$ operator $\cO_4$. First, we apply the Todorov operator \cite{Costa:2011mg} to restore the Lorentz indices of $\cO_1$ and $\cO_2$ in the index-free expression. Importantly, the resulting expression is invariant under the $\SO(d-2)$ subgroup that fixes $p$ and $z_3$. As a result, if we dimensionally reduce the $\SO(d-1,1)$ irreps of $\cO_1,\cO_2$ into $\SO(d-2)$ irreps, the matrix should be block-diagonal, where each block corresponds to an $\SO(d-2)$ irrep. In general $d$, we can find the block-diagonal matrix by computing the $\SO(d-2)$ projectors and writing $\<\cO_1(p)|\wL[\cO_3](\oo,z_3)|\cO_2(p)\>$ as a linear combination of these projectors. In this paper, since we are only considering $d=3$ and $d=4$, it is more convenient to explicitly pick a basis for the $\SO(d-1,1)$ irreps and then evaluate the matrix in this basis. 

The basis we will use is the Gelfand-Tsetlin basis \cite{GTbasis} (see \cite{Kravchuk:2017dzd} for a review). The main idea of the basis is to dimensionally reduce the $\SO(d-1,1)$ irreps all the way down to $\SO(2)$, whose irreps are one-dimensional, so that each of them gives a basis vector. Moreover, since dimensional reduction by $1$ dimension is multiplicity-free, each vector is associated with a sequence of irreps from $\SO(d-1,1)$ to $\SO(2)$. The basis is thus particularly useful for our purpose since it makes manifest the block-diagonal structure of the $\SO(d-2)$-invariant expression $\<\cO_1(p)|\wL[\cO_3](\oo,z_3)|\cO_2(p)\>$.

As an example, let us consider $d=4$ and the case where both external operators are the leading spin-$4$ operator $\cO_4$. The dimensional reduction of the spin-$4$ representation of $\SO(3,1)$ is given by
\be\label{eq:dimensional_reduction_spin4}
\mathrm{Res}^{SO(3,1)}_{SO(2)}{\scriptsize\yng(4)} =\bigoplus_{m=-4}^{4}(5-|m|)\mathbf{1}_m,
\ee
where $\textbf{1}_m$ stands for the charge-$m$ representation of $\SO(2)$. In 4d, the stabilizer group for $\<\cO_4(p)|\wL[\cO_3](\oo,z_3)|\cO_4(p)\>$ is also $\SO(2)$. As a result, $\<\cO_4(p)|\wL[\cO_3](\oo,z_3)|\cO_4(p)\>$ can be written as $9$ matrices corresponding to the different $\SO(2)$ charges in \eqref{eq:dimensional_reduction_spin4}, and their dimensions are given by their multiplicities.

More explicitly, let us set $p=(1,0,0,0), z_3=(1,0,0,1)$. Then, for $m\geq 0$, the basis vectors associated with the charge-$m$ $\SO(2)$ representation are given by
\be\label{eq:GTbasis_spin4}
e_{+}^{\mu_1}\ldots e_{+}^{\mu_m} p^{\mu_{m+1}}\ldots p^{\mu_{m+k}}e_z^{\mu_{m+k+1}}\ldots e_z^{\mu_4},\quad k=0,\ldots,4-m,
\ee
where $e^\mu_{+}=\frac{e^\mu_x + ie^\mu_y}{\sqrt{2}}$. For negative $m$, we replace $e^\mu_{+}$ with $e^\mu_{-}=\frac{e^\mu_x - ie^\mu_y}{\sqrt{2}}$. To obtain the matrices, we contract \eqref{eq:GTbasis_spin4} with the indices of $\cO_4$ in $\<\cO_4(p)|\wL[\cO_3](\oo,z_3)|\cO_4(p)\>$.

It turns out that the matrix for charge-$m$ is the same as the one for charge-$(-m)$, and therefore we just have $5$ different matrices for the spin-$4$ source. For the stress tensor source, the calculation is similar. The basis vectors can be constructed in the same way as \eqref{eq:GTbasis_spin4}, with those containing $p^\mu$ removed due to conservation. Therefore, in this case we simply have three $1\times 1$ matrices for $m=0,1,2$.

Combining everything, we find that in 4d the system \eqref{eq:FullSystem} can be written as $10$ different positive semidefinite matrices,
\be
M^{(\cE)}_{m} \succeq 0 ,\quad M^{(\cE_4)}_m \succeq 0,\quad m=0,1,2,3,4,
\ee
where $M_m$ is $(6-m)\times(6-m)$ for $m=0,1,2$ and $(5-m)\times(5-m)$ for $m=3,4$. The entries of the matrices are of the form
\be\label{eq:Mij_eq}
\p{M_m}_{ij} = c_{ij}(\tau_4) +  \vec v_{ij}(\tau_4)\. \vec \l,
\ee
where $\vec \l$ is
\be\label{eq:OPE_ratios}
\vec \l=(\tfrac{\vec \l_{TTT}}{c}, \tfrac{\vec \l_{TT\cO_4}}{\sqrt{c}}, \vec \l_{\cO_4 T \cO_4},\sqrt{c}\vec \l_{\cO_4 \cO_4 \cO_4}).
\ee
Here, $\vec \l_{TTT},\vec \l_{TT\cO_4},\ldots$ are the independent OPE coefficients reviewed in section \ref{sec:3pt_functions}, and $c=\frac{\pi^4}{40}c_T$ is the $c$-anomaly. Note that here we have already used the Ward identities to remove one coefficient from $\vec \l_{TTT}$ and two coefficients from $\vec \l_{\cO_4T\cO_4}$, which is why we have the constant terms $c_{ij}(\tau_4)$ in \eqref{eq:Mij_eq}.

Another feature of the matrices $M^{(\cE)}_{m}$ is that they depend only on the ratios $\frac{\vec \l_{TTT}}{c}, \frac{\vec \l_{TT\cO_4}}{\sqrt{c}}$. More precisely, one can find a diagonal matrix $U$ which rescales the external $|T\>$ state such that
\be
U M^{(\cE)}_{c,\vec \l_{TTT},\vec \l_{TT\cO_4},\vec \l_{\cO_4 T \cO_4}} U = M^{(\cE)}_{1,\frac{\vec \l_{TTT}}{c},\frac{\vec \l_{TT\cO_4}}{\sqrt{c}},\vec \l_{\cO_4 T \cO_4}}.
\ee
This transformation preserves positive semidefiniteness, and therefore does not change our bounds. Similarly, one can show that after adding $M^{(\cE_4)}$, our bounds depend only on the variables in \eqref{eq:OPE_ratios}.

In summary, the calculation above gives the expressions for the matrices $M^{(\cE)}_{m}, M^{(\cE_4)}_{m}$ in terms of the independent OPE coefficients. Fixing the value of $\tau_4$, we would then like to solve the problem
\be\label{eq:4D_SDP_problem}
\text{maximize/minimize}&~\frac{a}{c}~\text{over}~\vec \l~\text{such that} \nn \\
&~M^{(\cE)}_{m} \succeq 0 ,\quad M^{(\cE_4)}_m \succeq 0,\quad m=0,1,2,3,4,~\text{and} \nn \\
&~\text{extra assumptions on}~\l_{TT\cO_4}.
\ee
Both $\frac{a}{c}$ and the entries of $M^{(\cE)}_{m}, M^{(\cE_4)}_m$ can be written as $c_0+\vec v \.\vec \l$ for some constant $c_0$ and vector $\vec v$. Therefore, this is a semidefinite program (SDP) that can be solved numerically using the semidefinite program solver \texttt{SDPB} \cite{Simmons-Duffin:2015qma,Landry:2019qug}. To make the bound on $a/c$ stronger than the original Hofman-Maldacena bound, we also need to impose some extra assumptions on the $\vec \l_{TT\cO_4}/\sqrt{c}$ coefficients. We will mainly focus on two types of assumptions, either fixing their values $\vec \l_{TT\cO_4}/\sqrt{c} = \vec \l_0^*$, or imposing an overall lower bound on all of them.

The construction of the positive matrices for $d=3$ is similar. In this case, the stabilizer group is trivial, and one can just pick the basis vectors to be simple generalizations of the ones used in \cite{Cordova:2017zej}. In the end, one gets two $11\times 11$ matrices, $M^{(\cE)}_{\text{3d}}$ and $M^{(\cE_4)}_{\text{3d}}$, one from the ANEC and one from the spin-4 ANEC, and both of them are positive semidefinite. We can then use \texttt{SDPB} to solve an optimization problem similar to \eqref{eq:4D_SDP_problem}:
\be\label{eq:3D_SDP_problem}
\text{maximize/minimize}&~x_{\text{even}}~\text{over}~\vec \l_{\text{3d}}~\text{such that} \nn \\
&~M^{(\cE)}_{\text{3d}} \succeq 0 ,\quad M^{(\cE_4)}_{\text{3d}} \succeq 0,~\text{and} \nn \\
&~\text{extra assumptions on}~\l_{TT\cO_4}.
\ee 
Here, $\vec \l_{\text{3d}}$ is similar to \eqref{eq:OPE_ratios}, but the independent OPE coefficients correspond to the 3d tensor structures, and we replace the $c$-anomaly with $c_T/c_B$. For parity-preserving CFTs, we set the coefficients of all the parity-odd structures to be zero.

The final positive matrices and the expressions for $\<\cO_1|\wL[\cO_3]|\cO_2\>$ are included in the ancillary file of this paper, which we describe in detail in appendix \ref{app:ancillary}.

\section{Bounds for 3d CFTs}\label{sec:bounds_3d}
In this section, we present the bounds obtained from imposing \eqref{eq:FullSystem} for 3d CFTs. We will first derive some analytic bounds that can be obtained from considering subsystems of \eqref{eq:FullSystem}. Then, we present the numerical bounds from the full system, and compare them with the 3d Ising CFT. These bounds depend on the leading spin-$4$ twist $\tau_4$. In general CFTs, the allowed range of $\tau_4$ is
\be\label{eq:tau4_range}
d-2 \leq \tau_4 \leq 2(d-2),
\ee
where the lower bound is the unitarity bound, and the upper bound follows from the existence of the $[TT]$ double-twist operator and the convexity of the leading twist \cite{Fitzpatrick:2012yx, Komargodski:2012ek, Nachtmann:1973mr}. So, in this section we will consider $\tau_4 \in [1,2]$ for the leading spin-4 operator.

\subsection{Analytic bounds from subsystems}\label{sec:analytic_3d}
First, let us consider the first matrix in \eqref{eq:FullSystem},
\be
\bpm
\<T|\wL[T]|T\> && \<T|\wL[T]| \cO_4\> \\
\<\cO_4|\wL[T]|T\> && \<\cO_4|\wL[T]| \cO_4\> 
\epm \succeq 0.
\ee
It turns out that there are special choices of the polarization vector for $\cO_4$ such that the entry $\<\cO_4|\wL[T]| \cO_4\>$ depends only on certain linear combinations of $\l_{\cO_4 T \cO_4}$ that are completely fixed by the Ward identities in \eqref{eq:Ward_General}. In other words, by contracting the above matrix with certain special vectors, we can remove the dependence on the unfixed $\l_{\cO_4 T \cO_4}$ coefficients of the bottom-right entry, and it will just be a function of $\tau_4$. This allows us to write down bounds on $\l_{TTT}/c_T$ as a function of $\tau_4$ and $\l_{TT\cO_4}/\sqrt{c_T}$ without having to numerically solve a semidefinite program.

These special polarizations of $\cO_4$ have simple group-theoretic interpretations. In the frame where $p=(1,\vec 0)$, they correspond to the basis vectors of the irreps of the spatial rotation group $\SO(2)$ that fixes $p$ in $\<\cO_4(p)|\wL[T](\oo,z)|\cO_4(p)\>$. The allowed $\SO(2)$ charges are $m=0,\pm 1,\ldots, \pm 4$, and one can get the eigenstate $|\cO_4,m\>$ by contracting the indices of $\cO_4$ with the basis vector with $\SO(2)$ charge $m$. It then follows that $\<\cO_4,m|\wL[T](\oo,z)|\cO_4,m\>$ is independent of the direction of $z$, and thus is completely fixed by the Ward identity \eqref{eq:Ward_momentum}. A similar argument shows that $\<\cO_4,m|\wL[T](\oo,z)|\cO_4,m'\>=0$ for $|m-m'|=1$. Among these polarizations, we find that the one with $m=\pm 4$ is the only one that leads to nontrivial bounds at $\tau_4=1$. Therefore, we first focus on the analytic bound obtained from the $m=4$ polarization. The bounds from other polarizations will become important for larger $\tau_4$, which we will discuss in section \ref{sec:3d_genericO4}.

For parity-preserving 3d CFTs, we find the following analytic bound:
\be\label{eq:3d_analyticbound_Noodd_v2}
&\bpm
\frac{1+x_{\text{even}}}{2} & 0 & f_1(\tau_4)\tilde{x}_{4B} + f_2(\tau_4)\tilde{x}_{4F}  \\ 
0  & \frac{1-x_{\text{even}}}{2}& f_2(\tau_4)\tilde{x}_{4B} + f_1(\tau_4)\tilde{x}_{4F} \\
f_1(\tau_4)\tilde{x}_{4B} + f_2(\tau_4)\tilde{x}_{4F} & f_2(\tau_4)\tilde{x}_{4B} + f_1(\tau_4)\tilde{x}_{4F} & \frac{\G(7+\tau_4)^2}{630(7+\tau_4)\G(6+2\tau_4)} 
\epm \succeq 0,
\ee
where we define
\be\label{eq:x4tilde_def}
\tilde{x}_{4B} = \frac{x_{4B}}{\sqrt{c_T/c_B}},\quad \tilde{x}_{4F} = \frac{x_{4F}}{\sqrt{c_T/c_B}},
\ee
which must be nonnegative due to the spin-4 ANEC. The two functions $f_1(\tau_4), f_2(\tau_4)$ are given by
\be
f_1(\tau_4)=\frac{\tau_4^4+18\tau_4^3+119\tau_4^2+342\tau_4+1200}{1680},\quad f_2(\tau_4) = \frac{(\tau_4-1)(\tau_4+10)(\tau_4^2+9\tau_4+48)}{1680}.
\ee
Note that one of the principal minors of \eqref{eq:3d_analyticbound_Noodd_v2} gives the usual ANEC bound $-1 \leq x_{\text{even}} \leq 1$. The full $3\times 3$ matrix then further shrinks the allowed range of $x_{\text{even}}$ depending on $\tau_4$, $\tilde{x}_{4B}$, and $\tilde{x}_{4F}$.

At $\tau_4=1$, we have $f_1=1, f_2=0$, and the matrix \eqref{eq:3d_analyticbound_Noodd_v2} reduces to
\be
\bpm
\frac{1+x_{\text{even}}}{2} & 0  & \tilde{x}_{4B}  \\
0 & \frac{1-x_{\text{even}}}{2} & \tilde{x}_{4F} \\ 
\tilde{x}_{4B} & \tilde{x}_{4F}  & 1
\epm \succeq 0,\qquad\qquad\quad (\tau_4=1).
\ee
One can see that the bound is saturated by the free scalar theory $x_{\text{even}}=1,\tilde{x}_{4B}=1, \tilde{x}_{4F}=0$ and the free fermion theory $x_{\text{even}}=-1,\tilde{x}_{4B}=0, \tilde{x}_{4F}=1$.

From \eqref{eq:3d_analyticbound_Noodd_v2}, one can also obtain upper bounds on the $\l_{TT\cO_4}$ coefficients, similar to the bounds on $\l_{TT\phi}$ for scalar $\phi$ derived in \cite{Cordova:2017zej}. In particular, we have
\be\label{eq:x4tilde_bound_analytic}
h(\tau_4)(\tilde{x}_{4B}+\tilde{x}_{4F}) \leq 1,
\ee
where
\be\label{eq:3d_hfunc_def}
h(\tau_4) = \frac{1}{4\G(\tau_4+3)}\sqrt{\frac{(\tau_4+7)\G(6+2\tau_4)}{70}}.
\ee
Note that $1/h(\tau_4)$ is a decreasing function, and $h(\tau_4=1) = 1$. Therefore, at $\tau_4=1$ we have $\tilde{x}_{4B}+\tilde{x}_{4F} \leq 1$, which is again saturated by the free scalar and free fermion theories.

Including parity-odd structures, the analytic bound for general 3d CFTs is given by
\be\label{eq:3d_analyticbound_withodd_v2}
&\scalemath{0.88}{\bpm
\frac{1+x_{\text{even}}}{2} & \frac{ix_{\text{odd}}}{2} & f_1(\tau_4)\tilde{x}_{4B} + f_2(\tau_4)\tilde{x}_{4F}+\frac{i\tilde{x}_{\text{4odd}}}{2}  \\ 
 -\frac{ix_{\text{odd}}}{2}  & \frac{1-x_{\text{even}}}{2}& f_2(\tau_4)\tilde{x}_{4B} + f_1(\tau_4)\tilde{x}_{4F}-\frac{i\tilde{x}_{\text{4odd}}}{2} \\
f_1(\tau_4)\tilde{x}_{4B} + f_2(\tau_4)\tilde{x}_{4F} - \frac{i\tilde{x}_{\text{4odd}}}{2}& f_2(\tau_4)\tilde{x}_{4B} + f_1(\tau_4)\tilde{x}_{4F}+\frac{i\tilde{x}_{\text{4odd}}}{2} & \frac{\G(7+\tau_4)^2}{630(7+\tau_4)\G(6+2\tau_4)} 
\epm \succeq 0.}
\ee

As an application, we show that the analytic bound \eqref{eq:3d_analyticbound_withodd_v2} enables us to derive bounds on the subleading corrections to the solution of \cite{Maldacena:2012sf} with slightly broken higher-spin symmetry, which saturates the ANEC. Recall that the solution is given by
\be\label{eq:3d_largeN_sol_LO}
x_{\text{even}}&=\frac{\tilde{\l}^2-1}{1+\tilde{\l}^2}, \quad x_{\text{odd}} = \frac{2\tilde{\l}}{1+\tilde{\l}^2}, \nn \\
\tilde{x}_{4B} &= \frac{\tilde{\l}^2}{1+\tilde{\l}^2}, \quad \tilde{x}_{4F} = \frac{1}{1+\tilde{\l}^2},\quad \tilde{x}_{4\text{odd}} = \frac{2\tilde{\l}}{1+\tilde{\l}^2}.
\ee
In addition, the spin-$4$ current gets a small anomalous dimension $\tau_4 - 1 = \g_4 \sim \frac{\#}{\tilde{N}}$. Because of this, the solution above must receive $1/\tilde{N}$ corrections to be consistent with the ANEC and the spin-4 ANEC, since the leading order solution \eqref{eq:3d_largeN_sol_LO} violates \eqref{eq:3d_analyticbound_withodd_v2} for $\g_4>0$. The analytic bound we found above can be used to constrain these $1/\tilde{N}$ corrections. Let us write the corrections as\footnote{We define $\tilde{\l}$ by $\tilde{\l}^2\equiv n_B/n_F$ (with the sign of $\tilde{\l}$ fixed by the sign of $n_{\textrm{odd}}$), and therefore $x_{\text{even}}$ does not receive corrections.}
\be
x_{\text{even}}&=\frac{\tilde{\l}^2-1}{1+\tilde{\l}^2}, \quad x_{\text{odd}} =\frac{2\tilde{\l}}{1+\tilde{\l}^2} +\a_{\text{odd}}\g_4, \nn \\ \tilde{x}_{4B} &=\frac{\tilde{\l}^2}{1+\tilde{\l}^2} +\a_{4B}\g_4, \quad \tilde{x}_{4F} =\frac{1}{1+\tilde{\l}^2} +\a_{4F}\g_4, \quad \tilde{x}_{4\text{odd}} =\frac{2\tilde{\l}}{1+\tilde{\l}^2} +\a_{4\text{odd}}\g_4.
\ee
For the leading-order solution \eqref{eq:3d_largeN_sol_LO} and $\g_4=0$, the matrix \eqref{eq:3d_analyticbound_withodd_v2} has rank 1. Hence, at first order in $\g_4$, the general positivity constraints come from requiring the $O(\g_4)$ corrections to be positive semidefinite on the two-dimensional null space of the leading-order matrix. Here, for simplicity we only show some (non-optimal) constraints obtained from expanding the $2\times 2$ minors of \eqref{eq:3d_analyticbound_withodd_v2} to first order in $\g_4$. We find
\be
\a_{\text{odd}}\tilde{\l} \leq 0,\quad \a_{4B} \leq -\frac{\a_{4\text{odd}}}{2\tilde{\l}}-\frac{743}{1680},\quad  \a_{4F} \leq -\frac{\a_{4\text{odd}}\tilde{\l}}{2}-\frac{743}{1680},
\ee
and the constraint from the spin-4 ANEC is
\be
\a_{4B}+\a_{4F}\tilde{\l}^2-\a_{4\text{odd}}\tilde{\l} \geq 0.
\ee
Together, they imply
\be
\a_{4\text{odd}}\tilde{\l} \leq -\frac{743}{840}\frac{\tilde{\l}^2}{1+\tilde{\l}^2}.
\ee

\subsubsection{Bounds for generic $\cO_4$}\label{sec:3d_genericO4}

The analytic bound \eqref{eq:3d_analyticbound_Noodd_v2} comes from imposing the ANEC in a linear combination of states created by $T$ and $\cO_4$. This bound remains valid even if $\cO_4$ is not the leading spin-$4$ operator. The difference is that now there is no spin-4 ANEC, and hence $\tilde{x}_{4B}$ and $\tilde{x}_{4F}$ do not have to be positive. For parity-preserving theories, the bounds on $\tilde{x}_{4B}$ and $\tilde{x}_{4F}$ then become
\be\label{eq:x4_generic_bound}
|\tilde{x}_{4B}+\tilde{x}_{4F}| &\leq \frac{1}{h(\tau_4)},\quad |\tilde{x}_{4B}-\tilde{x}_{4F}| \leq K_4(\tau_4),\qquad\quad \text{(generic $\cO_4$)},
\ee
where $h(\tau_4)$ is defined by \eqref{eq:3d_hfunc_def}, and the expression for $K_4(\tau_4)$ is given in appendix \ref{app:Moredetails}. As mentioned above, one can also obtain additional bounds by contracting $\cO_4$ with polarizations with other $\SO(2)$ charges. In fact, since $\<\cO_4,m|\wL[T](\oo,z)|\cO_4,m'\>$ vanishes for $|m-m'|=1$, we can even consider two polarizations with neighboring $\SO(2)$ charges at the same time. We find that these polarizations lead to additional bounds on $|\tilde{x}_{4B}-\tilde{x}_{4F}|$,
\be\label{eq:x4_generic_bound_lowerm}
|\tilde{x}_{4B}-\tilde{x}_{4F}| \leq \p{\frac{1}{K_m(\tau_4)^2} + \frac{1}{K_{m+1}(\tau_4)^2}}^{-\frac{1}{2}},\quad m=0,1,2,3,\quad \text{(generic $\cO_4$)},
\ee
where the expressions for $K_m(\tau_4)$ are also given in appendix \ref{app:Moredetails}.

As $\tau_4$ increases, the bound on $|\tilde{x}_{4B}-\tilde{x}_{4F}|$ from lower values of $m$ becomes stronger, and in the large-$\tau_4$ limit the $m=0$ case dominates. More precisely, in the $\tau_4 \to \oo$ limit, we have
\be
|\tilde{x}_{4B}+\tilde{x}_{4F}| & \leq \sqrt{35}\pi^{\frac{1}{4}}2^{-\tau_4}\tau_4^{-\frac{3}{4}} \p{1+O(\tau_4^{-1})},\nn \\
|\tilde{x}_{4B}-\tilde{x}_{4F}| &\leq 35\sqrt{2}\pi^{\frac{1}{4}}2^{-\tau_4}\tau_4^{-\frac{3}{4}} \p{1+O(\tau_4^{-1})},\qquad \tau_4 \to \oo,
\ee
where the bound on $|\tilde{x}_{4B}+\tilde{x}_{4F}|$ comes from $h(\tau_4)$ and the bound on $|\tilde{x}_{4B}-\tilde{x}_{4F}|$ comes from $K_0(\tau_4)$. We see that the bound constrains the allowed range of $\tilde{x}_{4B}$ and $\tilde{x}_{4F}$ to be a rectangle whose size shrinks as $2^{-\tau_4}\tau_4^{-\frac{3}{4}}$ in the $\tau_4 \to \oo$ limit. These bounds give constraints on the asymptotic behavior of the $\l_{TT\cO_4}$ coefficients for a heavy spin-4 operator $\cO_4$, and are direct generalizations of the bound on $\l_{TT\phi}$ considered in \cite{Cordova:2017zej}. It would also be interesting to compare them to the asymptotic behavior derived from the Euclidean bootstrap \cite{Pappadopulo:2012jk, Mukhametzhanov:2018zja} by generalizing their results to the case of external stress tensors.

In the scalar case \cite{Cordova:2017zej}, one can further obtain a bound on $\sum_{\phi} \l_{TT\phi}^2$ which involves all the scalars in the CFT. This follows from the fact that $\l_{\phi T \phi'}=0$ for $\phi \neq \phi'$. However, in the spin-$4$ case, $\<\cO_4 T \cO'_4\> \neq 0$ for $\cO_4\neq \cO'_4$, and therefore the expression for $\<\cO_4(p)|\wL[T](\oo,z)|\cO_4'(p)\>$ with general polarizations will involve many additional unknown OPE coefficients $\l_{\cO_4 T \cO_4'}$. Fortunately, we can also eliminate these coefficients by using the same polarizations with fixed $\SO(2)$ charge discussed above. In particular, the same argument using the Ward identity implies that $\<\cO_4(p),m|\wL[T](\oo,z)|\cO_4'(p),m'\>$ must vanish for $|m-m'|=0, 1$. This allows us to derive bounds involving the sum of $\l_{TT\cO_4}^2$ over spin-4 operators. For simplicity, we consider only the parity-even operators. We find
\be\label{eq:3d_sum_bound}
&\bpm \frac{1+x_{\text{even}}}{2} & 0 \\ 0 & \frac{1-x_{\text{even}}}{2} \epm - \sum_{\cO_4} \p{b^{(m_0)\,T}_{\cO_4}b^{(m_0)}_{\cO_4}+b^{(m_0+1)\,T}_{\cO_4}b^{(m_0+1)}_{\cO_4}} \succeq 0, \qquad m_0=0,\ldots,4, \nn \\[4pt]
&b^{(m)}_{\cO_4} = \begin{cases}
\dfrac{1}{K_4(\tau_4)}\p{f_1(\tau_4)\tilde{x}_{4B}+f_2(\tau_4)\tilde{x}_{4F},\ f_2(\tau_4)\tilde{x}_{4B}+f_1(\tau_4)\tilde{x}_{4F}}, & m=4, \\[10pt]
\dfrac{\tilde{x}_{4B}-\tilde{x}_{4F}}{2K_{m}(\tau_4)}\p{1,\,-1}, & m=1,2,3, \\[10pt]
\dfrac{\tilde{x}_{4B}-\tilde{x}_{4F}}{K_0(\tau_4)}\p{1,\,0}, & m=0,
\end{cases}
\ee
and $b^{(5)}_{\cO_4}\equiv 0$, so that for $m_0=4$ all the operators are in the state with $m=4$. A simple example of this bound is when we pick the polarization with $m=0$ for all the parity-even spin-4 operators, which gives
\be
\sum_{\cO_4} \frac{\p{\tilde{x}_{4B}-\tilde{x}_{4F}}^2}{K_0(\tau_4)^2} \leq \frac{1+x_{\text{even}}}{2} = \frac{n_B}{c_T/c_B},
\ee
which is directly analogous to the bound involving $\sum_{\phi}\l_{TT\phi}^2$ and $n_B$ derived in \cite{Cordova:2017zej}.

Finally, from \eqref{eq:3d_sum_bound} we can also derive bounds that are independent of $x_{\text{even}}$,
\be\label{eq:3d_sum_bound_simple}
&\sum_{\cO_4} h(\tau_4)^2\p{\tilde{x}_{4B}+\tilde{x}_{4F}}^2 \leq 1,\quad \sum_{\cO_4} \frac{1}{K_{4}(\tau_4)^2}\p{\tilde{x}_{4B}-\tilde{x}_{4F}}^2\leq 1, \,  \nn \\
&\sum_{\cO_4} \p{\frac{1}{K_{m_0}(\tau_4)^2}+\frac{1}{K_{m_0+1}(\tau_4)^2}}\p{\tilde{x}_{4B}-\tilde{x}_{4F}}^2\leq 1,\quad m_0=0,1,2,3,
\ee
which are generalizations of \eqref{eq:x4_generic_bound} and \eqref{eq:x4_generic_bound_lowerm}.

One should also note that the bound on $x_{4B},x_{4F}$ does not constrain operators with $\tau_4=2+2n$ for $n=1,2,\ldots$. This can be seen from \eqref{eq:3D_x4_in_lambda}, which shows that the change-of-basis matrix from embedding space coefficients to $x_{4B},x_{4F}$ vanishes for $\tau_4=4,6,8,\ldots$. Equivalently, both $\<\cO_4|\wL[T]|T\>$ and $\<T|\wL[\cO_4]|T\>$ vanish for $\tau_4=2+2n, n=1,2,\ldots$. The $n=0$ case ($\tau_4=2$) is slightly different, and we will discuss it in the next subsection.

Recently, the authors of \cite{Belin:2026wkc} used the positivity of the two-point energy correlator in a state created by the stress tensor with averaged polarization to derive similar bounds on $\l_{TT\cO_4}$ in 4d CFTs. We will compare their bounds with ours later in section \ref{sec:bounds_4d}. It would also be interesting to consider their calculation in 3d and compare the result with our bounds here.

\subsection{Numerical bounds from the full system}

\begin{figure}
        \centering
        \begin{overpic}[scale=0.47]{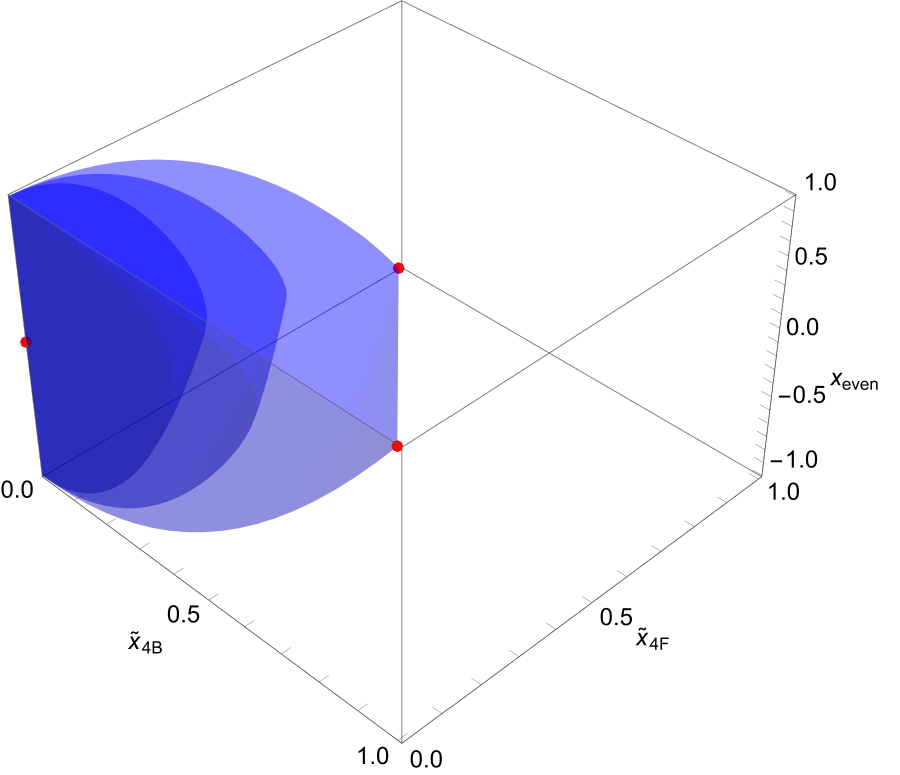}
        \put(46,36){\scriptsize FS}
        \put(46,56){\scriptsize FF}
        \put(-9,47){\scriptsize MFT}
    \end{overpic}
    \hspace{1mm}
    \begin{overpic}[scale=0.5]{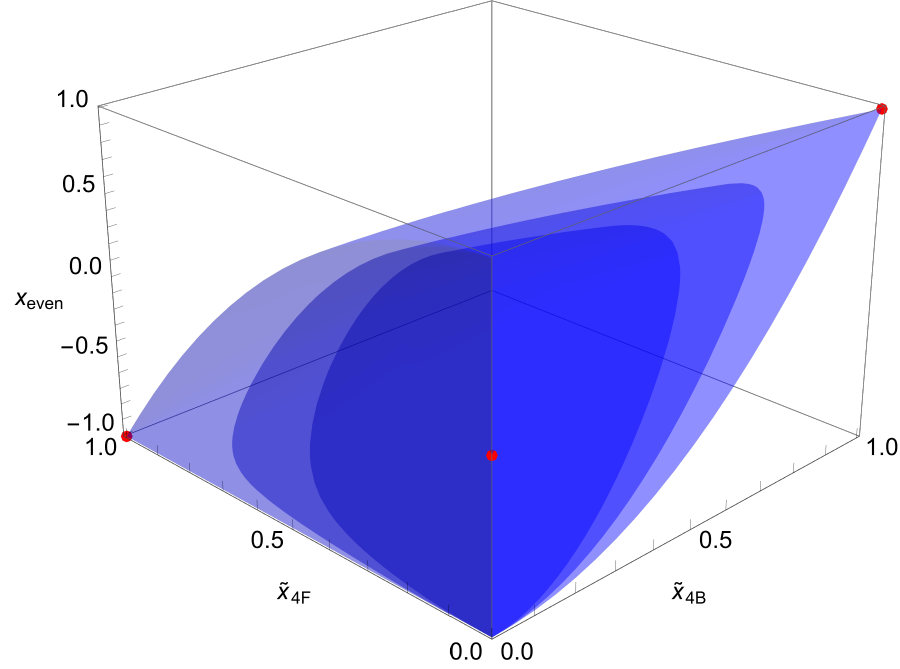}
        \put(100,61){\scriptsize FS}
        \put(12,20){\scriptsize FF}
        \put(50,18.5){\scriptsize MFT}
    \end{overpic}
    \caption{Allowed range of $x_{\text{even}}=\frac{n_B-n_F}{c_T/c_B}$ for parity-preserving 3d CFTs as a function of $\tilde{x}_{4B},\tilde{x}_{4F}$ for $\tau_4=1,1.5,1.9999$ (from the largest to the smallest region), viewed from two different angles. The three red dots represent the free real scalar theory (FS), free Majorana fermion theory (FF), and mean field theory (MFT). For $\tau_4=2$, the allowed region shrinks to the vertical line at $\tilde{x}_{4B}=\tilde{x}_{4F}=0$. See the discussion of MFT in the main text for details.}
    \label{fig:x4plots}
\end{figure}

We now present the numerical bounds from considering the full system \eqref{eq:FullSystem} in 3d CFTs. We first consider parity-preserving 3d CFTs. Our first goal is to explore how the original ANEC bound $-1 \leq x_{\text{even}} \leq 1$ changes as a function of $\tau_4$ and $\l_{TT\cO_4}/\sqrt{c_T}$. Using the method described in section \ref{sec:Positive_matrices}, we can numerically compute the maximum and minimum of $x_{\text{even}}$ for fixed values of $\tau_4$, $\tilde{x}_{4B}$, and $\tilde{x}_{4F}$. This allows us to obtain the allowed region in the $(\tilde{x}_{4B},\tilde{x}_{4F},x_{\text{even}})$-space for a fixed $\tau_4$, and we show the results for $\tau_4=1,1.5$, and $1.9999$ in figure \ref{fig:x4plots}.

As expected, from figure \ref{fig:x4plots} one can see that when $\tilde{x}_{4B}=\tilde{x}_{4F}=0$, the allowed region of $x_{\text{even}}$ agrees with the original Hofman-Maldacena bound $-1 \leq x_{\text{even}} \leq 1$. On the other hand, the bound on $x_{\text{even}}$ becomes strictly stronger for any nonzero $\tilde{x}_{4B}, \tilde{x}_{4F}$, and eventually there is no allowed value for $x_{\text{even}}$ when $\tilde{x}_{4B}, \tilde{x}_{4F}$ are too large. We also observe that the allowed region shrinks as $\tau_4$ increases from $1$ to $2$. For $\tau_4=1$, the two free theory points sit exactly on the boundary of the allowed region. Of course, we know that for $\tau_4=1$, the two free theory points should be the only physical solutions due to the higher-spin symmetry \cite{Maldacena:2011jn}. Our results here simply show that imposing the ANEC and the spin-4 ANEC alone does not imply this. In particular, we did not impose the higher-spin Ward identity for $\cO_4$, which was crucial for the argument in \cite{Maldacena:2011jn}.

\begin{figure}
	\centering
	\begin{overpic}[scale=0.65]{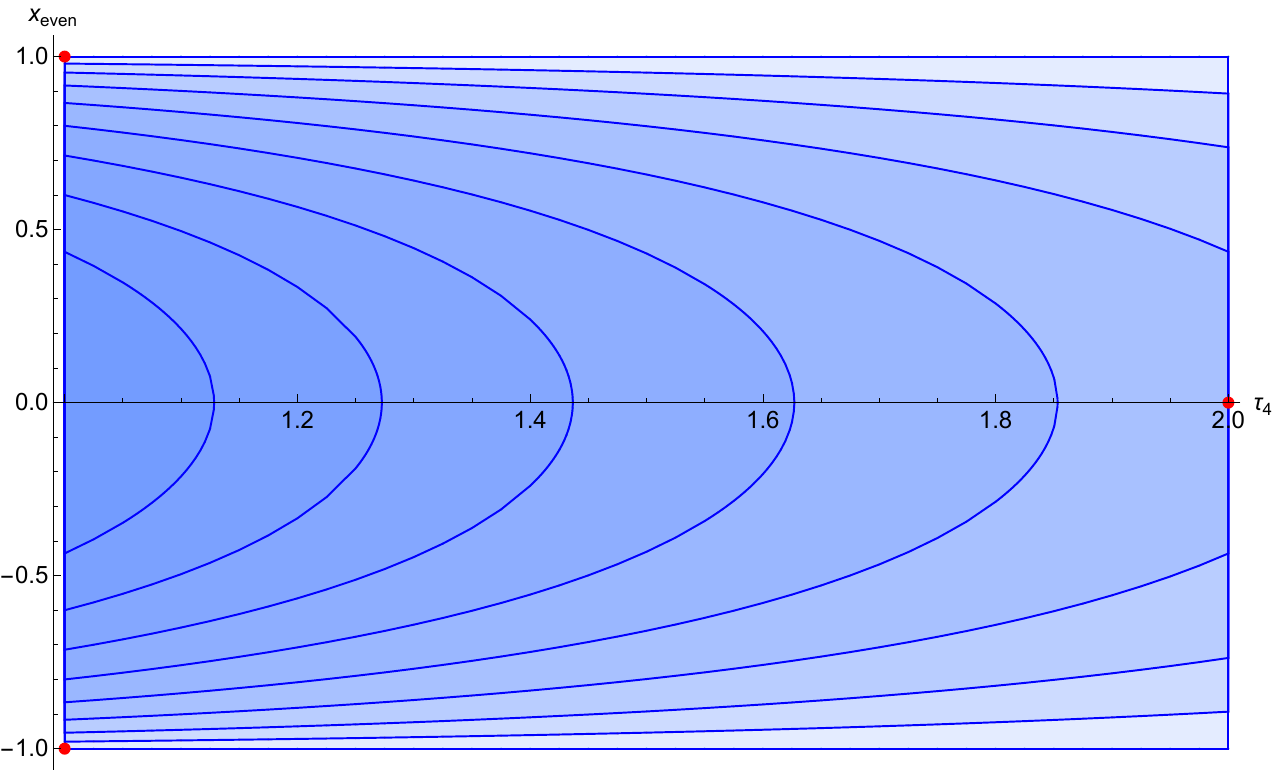}
        \put(4.5,56.8){\scriptsize FS}
        \put(4.5,-0.3){\scriptsize FF}
        \put(90.5,29.5){\scriptsize MFT}
    \end{overpic}
	\caption{Bounds on $x_{\text{even}}\equiv \frac{n_B-n_F}{c_T/c_B}$ as a function of the leading spin-$4$ twist $\tau_4$ for parity-preserving 3d CFTs. The different allowed regions correspond to different $x^{\text{min}}_{4}=\{0,0.1,0.15,0.2,0.25,0.3,0.35,0.4,0.45\}$. There is no allowed region for $x^{\text{min}}_{4}> 0.5$. The red dots represent the free scalar (FS), the free fermion (FF), and the mean field theory (MFT). Note that any point at $\tau_4=2$ is disallowed for $x^{\text{min}}_4>0$. (See the discussion of MFT in the main text.)}
	\label{fig:3D_xeven_vs_tau4}
\end{figure}

Another way to illustrate our result is to plot $x_{\text{even}}$ as a function of $\tau_4$. As one can see from figure \ref{fig:x4plots}, without extra assumptions, the $\tilde{x}_{4B}=\tilde{x}_{4F}=0$ point implies that we simply have $-1 \leq x_{\text{even}} \leq 1$ for any value of $\tau_4$. To exclude this decoupling point, we can additionally impose that $x^{\text{min}}_{4}\equiv \min(\tilde{x}_{4B},\tilde{x}_{4F})$ must be strictly positive. In other words, we impose $\tilde{x}_{4B} \geq x^{\text{min}}_{4}, \tilde{x}_{4F} \geq x^{\text{min}}_{4}$ for some nonzero $x^{\text{min}}_{4}$. These constraints can be easily added to the SDP problem given by \eqref{eq:3D_SDP_problem}. Note that nonzero $x^{\text{min}}_{4}$ excludes both free theory points since the free scalar has $\tilde{x}_{4F}=0$ and the free fermion has $\tilde{x}_{4B}=0$. The resulting bounds are plotted in figure \ref{fig:3D_xeven_vs_tau4}, where we plot the allowed region in the $(\tau_4,x_{\text{even}})$-plane for different values of $x^{\text{min}}_{4}$. As expected, we observe that the bound on $x_{\text{even}}$ gets stronger for any interacting CFT with $\tau_4>1$ and $x^{\text{min}}_{4}>0$. As one increases $x^{\text{min}}_{4}$, the allowed range of $x_{\text{even}}$ for fixed $\tau_4$ shrinks and eventually disappears, which is consistent with the analytic upper bound on $\tilde{x}_{4B} + \tilde{x}_{4F}$ given by \eqref{eq:x4tilde_bound_analytic}. In particular, the analytic bound implies that $\tilde{x}_{4B} + \tilde{x}_{4F}\leq 1$ for all $\tau_4$, and indeed we find that there is no allowed region for $x^{\text{min}}_{4}> 0.5$.

It would be interesting to compare our results to the numerical bootstrap. In particular, the 3d stress tensor bootstrap for parity-preserving 3d CFTs \cite{Dymarsky:2017yzx} gives bounds on $x_{\text{even}}$ for different values of $\tau_4$ and $c_T$.\footnote{The bounds there are presented in terms of $\theta=\frac{\pi}{4}-\tan^{-1}(x_{\text{even}})$.} For $\tau_4 > 1$, the allowed range of $x_{\text{even}}$ from the 3d stress tensor bootstrap is smaller than the Hofman-Maldacena bound for any finite $c_T$, and $x_{\text{even}}=\pm 1$ can only be saturated for infinite $c_T$. This is consistent with our results, since infinite $c_T$ implies $\tilde{x}_{4B}=\tilde{x}_{4F}=0$. Unfortunately, we cannot make a more precise comparison, because our bounds cannot access $c_T$ itself, and the $c_T$-dependence only enters through the ratios $\frac{\l_{TTT}}{c_T/c_B}, \frac{\l_{TT\cO_4}}{\sqrt{c_T/c_B}}$, and $\sqrt{c_T/c_B}\l_{\cO_4\cO_4\cO_4}$. Nevertheless, it is expected that the numerical bootstrap can give upper bounds on $\l_{TT\cO_4}$, which, combined with the $c_T$ lower bound, can be compared to our upper bound on $\tilde{x}_{4B} + \tilde{x}_{4F}$ given by \eqref{eq:x4tilde_bound_analytic}. Additionally, by imposing a gap for the next-to-leading spin-4 dimension $\De'_4$ above the leading dimension $\De_4$, one expects to find a lower bound on $\l_{TT\cO_4}$. Therefore, it should be possible to make a plot similar to figure \ref{fig:3D_xeven_vs_tau4}, but with $x_4^{\text{min}}$ replaced with $\De'_4$ and $c_T$. It would be nice to make these concrete comparisons.

As mentioned above, the largest value for the leading spin-$4$ twist is $\tau_4=2$. This should correspond to the stress tensor mean field theory (MFT) where $\cO_4$ is given by the $[TT]$ double-twist operator. This theory is expected to be dual to pure gravity in $\textrm{AdS}_4$ and has infinite $c_T$ and $x_{\text{even}} = 0$. For $\tau_4=2$, from \eqref{eq:3D_x4_in_lambda} we can see that both $\tilde{x}_{4B}$ and $\tilde{x}_{4F}$ are proportional to $\l_{TT\cO_4}^{(1)}$, but with different signs. As a result, the spin-$4$ ANEC implies $\l_{TT\cO_4}^{(1)}=\tilde{x}_{4B}=\tilde{x}_{4F}=0$. This is consistent with the explicit MFT computation in \cite{Karateev:2018oml}, which gives $\l_{TT\cO_4}^{(1)}=0, \l_{TT\cO_4}^{(2)}=\sqrt{2}c_T$. However, we observe that our bounds in figures \ref{fig:x4plots} and \ref{fig:3D_xeven_vs_tau4} still allow nonzero $\tilde{x}_{4B}$ and $\tilde{x}_{4F}$ even for $\tau_4 \to 2^{-}$. This is because the solver allows $\l_{TT\cO_4}^{(1,2)}$ to be arbitrarily large, and so for $\tau_4<2$ it is always possible to make $\tilde{x}_{4B}$ and $\tilde{x}_{4F}$ both positive. In other words, the matrix in \eqref{eq:3D_x4_in_lambda} is non-degenerate for any $\tau_4 \in [1,2)$. As a result, the bounds in figures \ref{fig:x4plots} and \ref{fig:3D_xeven_vs_tau4} must have discontinuous jumps at $\tau_4=2$, so that only $\tilde{x}_{4B}=\tilde{x}_{4F}=0$ is allowed at $\tau_4=2$.\footnote{In order for there to be an allowed region for nonzero, finite $\tilde{x}_{4B}, \tilde{x}_{4F}$ in the $\tau_4 \to 2^{-}$ limit, one must have $\frac{\l_{TT\cO_4}^{(2)}}{\sqrt{c_T}}\sim \frac{1}{2-\tau_4}$. However, for a large-$c_T$ CFT approaching the stress tensor MFT, one has $\frac{\l_{TT\cO_4}^{(2)}}{\sqrt{c_T}}\sim \sqrt{c_T} \sim \frac{1}{\sqrt{2-\tau_4}}$, which grows more slowly. Therefore, it would be interesting to see if we can make the allowed region shrink continuously to $\tilde{x}_{4B}=\tilde{x}_{4F}=0$ in the $\tau_4 \to 2^{-}$ limit by imposing an additional condition on the behavior of $\frac{\l_{TT\cO_4}^{(2)}}{\sqrt{c_T}}$.}

\begin{figure}
\includegraphics[scale=0.45]{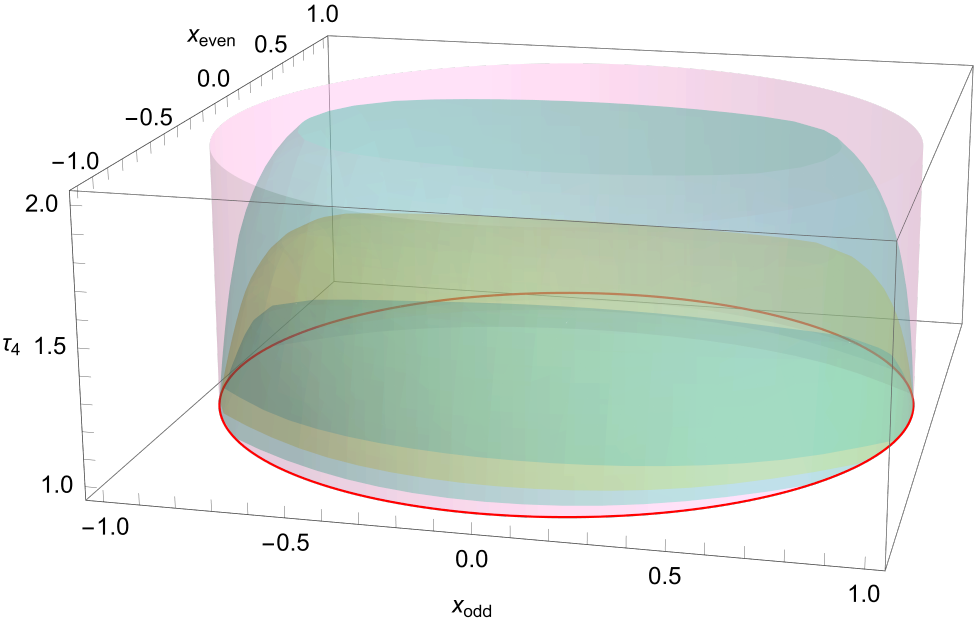}
    \hspace{6mm}
   \includegraphics[scale=0.45]{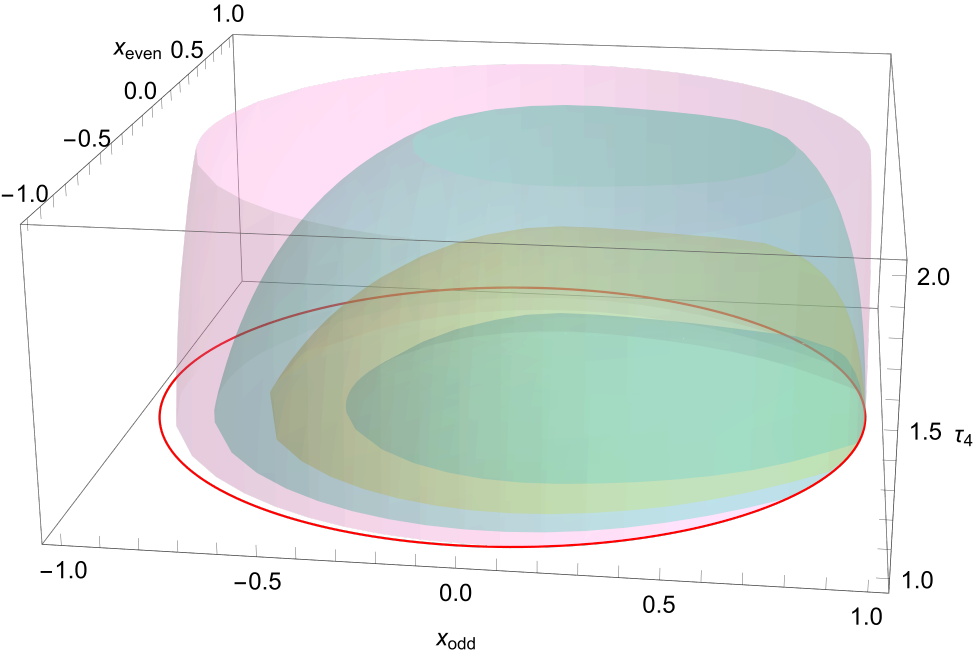}
    \caption{Allowed regions in the $(x_{\text{odd}},x_{\text{even}},\tau_4)$-space for general 3d CFTs. Left: allowed regions for $x_{4}^{\text{min}}=\{0,0.2,0.3,0.4\}$ and no constraint on $x_{4\text{odd}}$. Right: allowed regions for $x_{4\text{odd}}^{\text{min}}=0.15$ and the same values of $x_{4}^{\text{min}}$. The red circle at $\tau_4=1$ corresponds to the solution for large-$N$ Chern-Simons matter theories given in \cite{Maldacena:2012sf}.}
    \label{fig:x4_withodd}
\end{figure}

Let us now consider parity-violating 3d CFTs, and include the parity-odd structures. In this case, the ANEC bound \eqref{eq:xeven_xodd_ANEC_3d} implies that consistent 3d CFTs must have $x_{\text{even}}$ and $x_{\text{odd}}$ inside a circle with unit radius, which is saturated by the large-$N$ Chern-Simons matter theories considered in \cite{Maldacena:2012sf}. Using \eqref{eq:FullSystem}, we obtain the allowed $(x_{\text{odd}},x_{\text{even}})$ region as a function of $\tau_4$. Similarly, to obtain stronger bounds we impose extra assumptions on $x^{\text{min}}_{4}$, as well as another one for the parity-odd structure $x_{4\text{odd}} \geq x_{4\text{odd}}^{\text{min}}$. Note that when solving the SDP, we should include all the parity-odd OPE coefficients listed in table \ref{tab:3pt_structures}. The results for different assumptions on $x^{\text{min}}_4$ and $x_{4\text{odd}}^{\text{min}}$ are shown in figure \ref{fig:x4_withodd}, where we observe that the allowed $(x_{\text{odd}},x_{\text{even}})$ region shrinks as $\tau_4$ or $x^{\text{min}}_4$ increases. When there is no assumption on $x_{4\text{odd}}$, the region is symmetric around $x_{\text{odd}}=0$, whereas for a positive $x_{4\text{odd}}^{\text{min}}$ the region also moves toward the positive $x_{\text{odd}}$ direction.

Lastly, we can also use the spin-4 ANEC to obtain lower bounds on $\sqrt{c_T/c_B}|\l_{\cO_4\cO_4\cO_4}|$. We note that when computing the bounds in figures \ref{fig:x4plots}, \ref{fig:3D_xeven_vs_tau4}, and \ref{fig:x4_withodd}, imposing the full spin-4 ANEC matrix (i.e., the second matrix in \eqref{eq:FullSystem}) does not differ much from imposing just the positivity of its top-left entry $\<T|\wL[\cO_4]|T\>$. This is because the diagonal entry $\<\cO_4|\wL[\cO_4]|\cO_4\>$ is homogeneous in $\l_{\cO_4\cO_4\cO_4}$, which is allowed to be arbitrarily large by the constraints we impose, and therefore positive semidefiniteness of the full spin-4 ANEC matrix can be easily achieved. On the other hand, the spin-4 ANEC actually implies that $\<\cO_4|\wL[\cO_4]|\cO_4\>$ cannot be arbitrarily small, since the off-diagonal entry $\<T|\wL[\cO_4]|\cO_4\>$ cannot be arbitrarily small due to the Ward identities for $\l_{\cO_4T\cO_4}$. This enables us to derive lower bounds on $|\l_{\cO_4\cO_4\cO_4}|$. 

\begin{figure}
	\centering
	\begin{overpic}[scale=0.65]{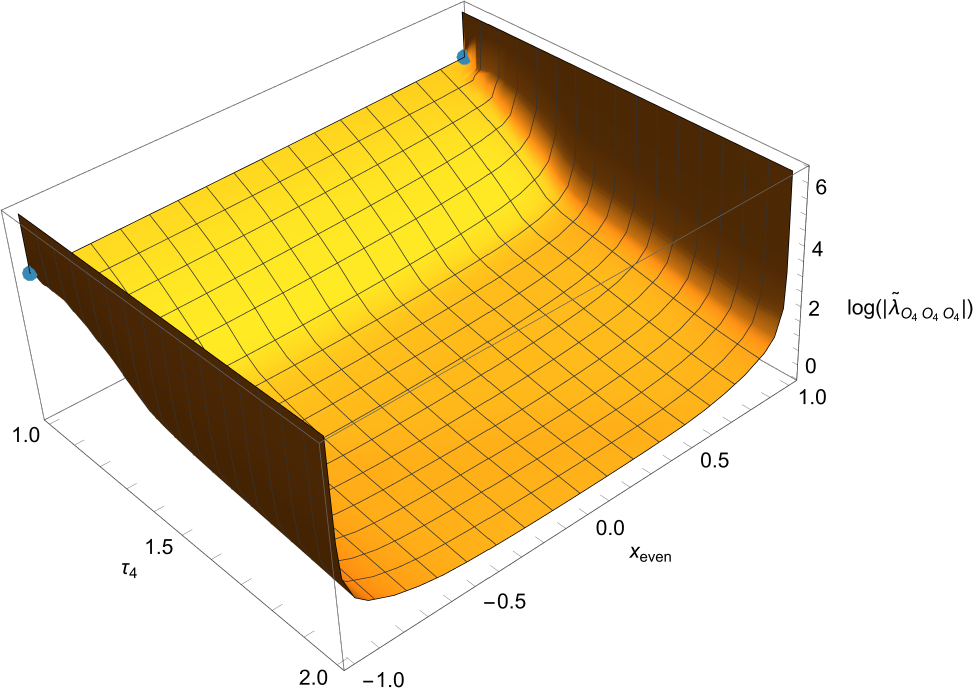}
        \put(42.5,65.8){\scriptsize FS}
        \put(-3.5,43){\scriptsize FF}
    \end{overpic}
	\caption{Lower bound on $\log(|\tilde{\l}_{\cO_4\cO_4\cO_4}|)$ as a function of $\tau_4$ and $x_{\text{even}}$ for parity-preserving 3d CFTs, with $|\tilde{\l}_{\cO_4\cO_4\cO_4}|$ defined in \eqref{eq:3D_lambdaO4_definition}. The points above the surface are allowed. For $\tau_4>1$, the lower bound goes to infinity as $x_{\text{even}}$ approaches $1$ or $-1$. For $\tau_4=1$, the lower bounds at $x_{\text{even}}=\pm 1$ are saturated by the free real scalar theory (FS) and the free Majorana fermion theory (FF), represented by the two blue dots.}
	\label{fig:O4Bound_3D}
\end{figure}

More precisely, we define
\be\label{eq:3D_lambdaO4_definition}
|\tilde{\l}_{\cO_4\cO_4\cO_4}| \equiv \sqrt{c_T/c_B} \max(|\l^{(i)}_{\cO_4\cO_4\cO_4}|),
\ee
where the maximum is over the independent tensor structures of $\<\cO_4\cO_4\cO_4\>$ in the basis given in the ancillary file. We then consider an SDP where we fix $\tau_4, x_{\text{even}}$, minimize $|\tilde{\l}_{\cO_4\cO_4\cO_4}|$, and impose \eqref{eq:FullSystem} as well as the extra condition $-|\tilde{\l}_{\cO_4\cO_4\cO_4}| \leq \sqrt{c_T/c_B} \l_{\cO_4\cO_4\cO_4}^{(i)} \leq |\tilde{\l}_{\cO_4\cO_4\cO_4}|$ for all tensor structures as constraints. Our result is shown in figure \ref{fig:O4Bound_3D}, where we plot the lower bound (in log scale) as a function of $\tau_4$ and $x_{\text{even}}$.

For $\tau_4>1$, we find that the lower bound diverges as $\frac{1}{\sqrt{1\mp x_{\text{even}}}}$ when approaching $x_{\text{even}} \to \pm 1$. This is consistent with the 3d stress tensor bootstrap result \cite{Dymarsky:2017yzx}, which shows that one must have $c_T \to \oo$ in order for $x_{\text{even}}$ to approach $\pm 1$ for $\tau_4>1$. For $\tau_4=1$, we find that the lower bounds at $x_{\text{even}} = \pm 1$ are saturated by the free theory values, which are $|\tilde{\l}_{\cO_4\cO_4\cO_4}|_B = \frac{414883}{8192}\sqrt{\frac{35}{2}}\approx 211.86$ for the free real scalar and $|\tilde{\l}_{\cO_4\cO_4\cO_4}|_F = \frac{1127}{32}\sqrt{\frac{35}{2}}\approx 147.33$ for the free Majorana fermion. 

The minimum of the surface is at $\tau_4=2$ and $x_{\text{even}}=0$, which implies that any parity-preserving 3d CFT must obey
\be
|\tilde{\l}_{\cO_4\cO_4\cO_4}| \geq 1.67872.
\ee
Note that the stress tensor MFT has $\tau_4=2, x_{\text{even}}=0$, and $\l^{(i)}_{\cO_4\cO_4\cO_4} \sim O(1)$. As a result, we have $|\tilde{\l}_{\cO_4\cO_4\cO_4}| \sim O(\sqrt{c_T})$, which satisfies the lower bound trivially in the $c_T \to \oo$ limit.

\subsection{Comparison with the 3d Ising CFT}\label{sec:3d_Ising}

The $\l_{TTT}$ and $\l_{TT\cO_4}$ OPE coefficients for the 3d Ising CFT were recently obtained from the conformal bootstrap \cite{Chang:2024whx, Chang:2026rut}, and in this subsection we test the 3d bounds derived above against these data.\footnote{All the comparisons in this subsection use the spectrum from $n_{\text{max}}=26$ with conservative assumptions.} Converting the OPE coefficients computed in \cite{Chang:2024whx, Chang:2026rut} to the convention of this paper, we find
\be\label{eq:Ising_values}
x^{\text{Ising}}_{\text{even}} = 0.97233,\quad \tilde{x}^{\text{Ising}}_{4B} = 0.96593,\quad \tilde{x}^{\text{Ising}}_{4F} = 0.00229,
\ee
and the twist of the leading spin-$4$ operator is $\tau_4^{\text{Ising}} = 1.02262$. First, one immediately sees that $\tilde{x}^{\text{Ising}}_{4B}$ and $\tilde{x}^{\text{Ising}}_{4F}$ are both positive, and thus the spin-$4$ ANEC in the stress tensor state is satisfied.

\begin{figure}
    \centering
    \begin{overpic}[width=0.49\linewidth]{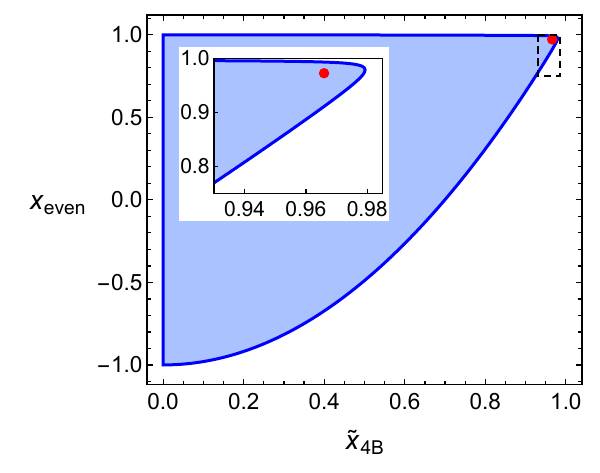}
        \put(44.1,65.4){\scriptsize Ising}
    \end{overpic}
    \hfill
    \begin{overpic}[width=0.49\linewidth]{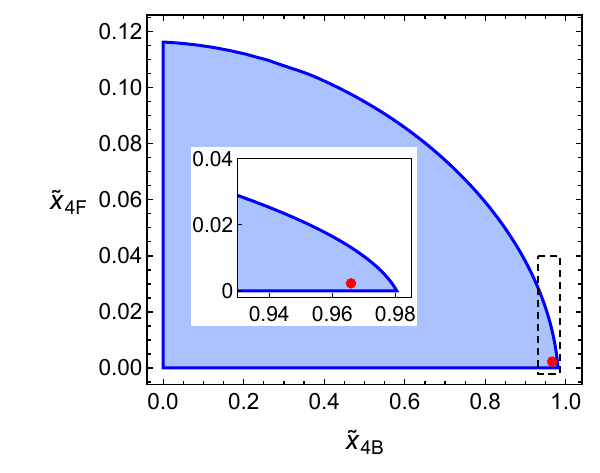}
        \put(50.6,33.4){\scriptsize Ising}
    \end{overpic}\\[3mm]
    \begin{overpic}[width=0.49\linewidth]{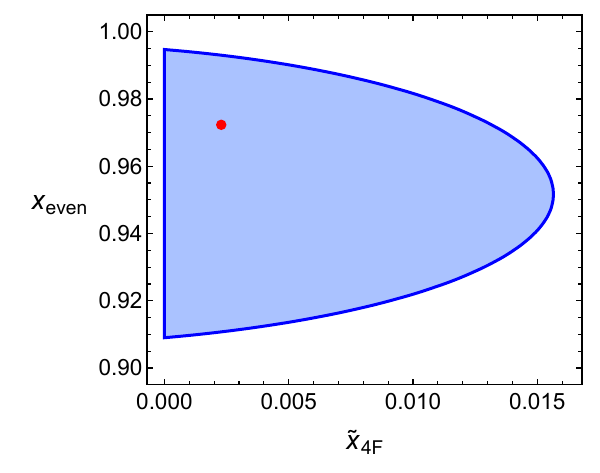}
        \put(39.3,56.7){\scriptsize Ising}
    \end{overpic}
    \caption{Three slices of the region allowed by \eqref{eq:FullSystem} for parity-preserving 3d CFTs at $\tau_4=1.02262$, the leading spin-$4$ twist in the 3d Ising CFT. All slices pass through the 3d Ising point \eqref{eq:Ising_values}, shown as the red dot. Top left: the allowed range of $x_{\text{even}}$ as a function of $\tilde{x}_{4B}$ at fixed $\tilde{x}^{\text{Ising}}_{4F}=0.00229$. Top right: the allowed region in the $(\tilde{x}_{4B},\tilde{x}_{4F})$-plane at fixed $x^{\text{Ising}}_{\text{even}}=0.97233$. In these two plots, the insets show the regions inside the dashed rectangles. Bottom: the allowed range of $x_{\text{even}}$ as a function of $\tilde{x}_{4F}$ at fixed $\tilde{x}^{\text{Ising}}_{4B}=0.96593$.}
    \label{fig:Ising_slices}
\end{figure}

To see how close the 3d Ising CFT is to the boundary of the region allowed by the full system \eqref{eq:FullSystem}, in figure \ref{fig:Ising_slices} we show three slices of the allowed region at the Ising value of $\tau_4$ that pass through the point \eqref{eq:Ising_values}, obtained by fixing $\tilde{x}_{4F}$, $x_{\text{even}}$, and $\tilde{x}_{4B}$ to their Ising values, respectively. It has been noted before that the $\frac{\l_{TTT}}{c_T}$ coefficient of the 3d Ising CFT $x^{\text{Ising}}_{\text{even}} = 0.97233$ is close to the Hofman-Maldacena bound $-1 \leq x_{\text{even}} \leq 1$, and the bosonic coefficient $n_B$ is much bigger than the fermionic coefficient $n_F$ \cite{Dymarsky:2017yzx, Chang:2024whx}. From \eqref{eq:Ising_values} and figure \ref{fig:Ising_slices}, we see that in the $(\frac{\l_{TTT}}{c_T},\frac{\l_{TT\cO_4}}{\sqrt{c_T}})$-space, the 3d Ising point is close to the boundary of the allowed region in the $\tilde{x}_{4B,F}$ directions as well, and similarly $\tilde{x}_{4B}$ is much bigger than $\tilde{x}_{4F}$.\footnote{More precisely, one has $n_F/n_B=0.014$ and $\tilde{x}_{4F}/\tilde{x}_{4B}=0.0024$ for the 3d Ising CFT, and so in the $\frac{\l_{TT\cO_4}}{\sqrt{c_T}}$ case the fermionic part is even smaller than in the $\frac{\l_{TTT}}{c_T}$ case.} Additionally, unlike the $\frac{\l_{TTT}}{c_T}$ case, for $\frac{\l_{TT\cO_4}}{\sqrt{c_T}}$ the sum of $\tilde{x}_{4B}$ and $\tilde{x}_{4F}$ is not fixed. We can therefore use this sum as a simple measure of the distance to the boundary. We have $\tilde{x}^{\text{Ising}}_{4B} + \tilde{x}^{\text{Ising}}_{4F}=0.9682$, while the largest value allowed by the full system \eqref{eq:FullSystem} at the Ising values of $\tau_4$ and $x_{\text{even}}$ is $0.9816$. In other words, the $\tilde{x}_{4B}+\tilde{x}_{4F}$ of the 3d Ising CFT is about $1.4\%$ below its largest value allowed by the ANEC and the spin-$4$ ANEC at fixed $\tau_4$ and $x_{\text{even}}$.

The spectra of \cite{Chang:2026rut} also contain subleading $\mathbb{Z}_2$-even, parity-even spin-$4$ operators and their $\<TT\cO_4\>$ coefficients, which allows us to test the bounds on the sum over parity-even spin-$4$ operators derived in section \ref{sec:3d_genericO4}. Since all the terms in these sums are nonnegative, the bounds must hold for any subset of the operators. Including the first eight $\mathbb{Z}_2$-even, parity-even spin-$4$ operators with $\De < 11$ in the spectrum, we find that \eqref{eq:3d_sum_bound} is satisfied for all $m_0$, and the first two bounds in \eqref{eq:3d_sum_bound_simple} are nearly saturated,
\be
\sum_{\cO_4} h(\tau_4)^2\p{\tilde{x}_{4B}+\tilde{x}_{4F}}^2 &\approx 0.9748 \leq 1,\nn \\
\sum_{\cO_4} \frac{1}{K_{4}(\tau_4)^2}\p{\tilde{x}_{4B}-\tilde{x}_{4F}}^2 &\approx 0.9345 \leq 1, \qquad\quad \text{(3d Ising)}.
\ee
The sums are dominated by the leading spin-$4$ operator, which alone contributes $0.9730$ and $0.9313$, respectively. This also implies that the total contribution of the remaining parity-even spin-$4$ operators of the 3d Ising CFT to the above sums must be at most $0.0252$ and $0.0655$, respectively, which is a strong constraint on their $\<TT\cO_4\>$ coefficients.

Finally, our lower bound on $|\tilde{\l}_{\cO_4\cO_4\cO_4}|$ defined in \eqref{eq:3D_lambdaO4_definition} gives a prediction for the 3d Ising CFT, whose $\l_{\cO_4\cO_4\cO_4}$ coefficients have not been computed. At the Ising values of $\tau_4$ and $x_{\text{even}}$, the bound shown in figure \ref{fig:O4Bound_3D} is $|\tilde{\l}_{\cO_4\cO_4\cO_4}| \geq 187.83$. We can obtain stronger bounds if we additionally fix $\tilde{x}_{4B}$ and $\tilde{x}_{4F}$ to their Ising values in the SDP, and we find
\be\label{eq:Ising_O4_bound}
|\tilde{\l}_{\cO_4\cO_4\cO_4}| \geq 194.78, \qquad\quad \text{(3d Ising)}.
\ee
Using $c_T/c_B=0.94654$, this implies that at least one of the $\l^{(i)}_{\cO_4\cO_4\cO_4}$ coefficients of the 3d Ising CFT must satisfy $|\l^{(i)}_{\cO_4\cO_4\cO_4}| \geq 200.21$.

\section{Bounds for 4d CFTs}\label{sec:bounds_4d}
In this section, we present the bounds for 4d CFTs. As in the 3d case, we first derive analytic bounds from subsystems, where we pick special polarizations for $\cO_4$ such that $\<\cO_4|\wL[T]|\cO_4\>$ becomes independent of the unfixed $\l_{\cO_4 T \cO_4}$ coefficients. Then, we present the numerical bounds from solving the full SDP \eqref{eq:4D_SDP_problem}. In this section, the leading spin-$4$ twist satisfies $2\leq \tau_4\leq 4$.

\subsection{Analytic bounds}\label{sec:analyic_4d}
In the 4d case, the special polarizations that remove the unfixed $\l_{\cO_4 T \cO_4}$ coefficients in $\<\cO_4(p)|\wL[T](\oo,z)|\cO_4(p)\>$ are given by certain vectors in the irreps of the $\SO(3)$ subgroup that fixes $p$. Each polarization is labeled by its $\SO(3)$ spin $\ell=0,1,2,3,4$, and is obtained by summing over states with all $\SO(2)$ charges $m=-\ell,\ldots,\ell$ with equal weights in the corresponding $\SO(3)$ spin-$\ell$ irrep, where the $\SO(2)$ subgroup fixes both $p$ and $z$, as discussed in section \ref{sec:Positive_matrices}. We will denote the state obtained in this way as $|\cO_4,\ell\>$. It then follows that $\<\cO_4,\ell |\wL[T](\oo,z)|\cO_4,\ell\>$ gives the trace over the spin-$\ell$ $\SO(3)$ irrep, and thus, by an argument similar to the 3d case, it is completely fixed by the Ward identities. Moreover, one can also show that $\<\cO_4,\ell=0|\wL[T](\oo,z)|\cO_4,\ell'=1\>$ vanishes. 

We find that the $\ell=4$ polarization is the only choice that gives a nontrivial bound at $\tau_4=2$, so let us first consider this bound. For the $\ell=4$ polarization, the analytic bound from the ANEC matrix can be written as
\be\label{eq:4D_analytic_bound}
\bpm
\frac{n_B}{120c} & 0 & 0  \\
0 & \frac{n_F}{20c} & 0 \\
0 & 0 & \frac{n_V}{10c} 
\epm - \frac{A^{(4)}(\tau_4,y_4)^TA^{(4)}(\tau_4,y_4)}{D_4(\tau_4)} \succeq 0,
\ee
where
\be
D_4(\tau_4)
=
\frac{
4^{-2-\tau_4}
(3+\tau_4)^2(4+\tau_4)^2(5+\tau_4)^2(6+\tau_4)^2
}{
1225(7+\tau_4)
},
\ee
and $A^{(4)}=(A_1^{(4)},A_2^{(4)},A_3^{(4)})$, $A^{(4)}_{i}(\tau_4,y_{4})= f^{(4)}_{i1}(\tau_4)y_{4B} + f^{(4)}_{i2}(\tau_4)y_{4F} + f^{(4)}_{i3}(\tau_4)y_{4V}$. The index $i=1,2,3$ corresponds to the $\SO(2)$ charge $0,\pm 1,\pm 2$ polarizations of the stress tensor. Additionally, the spin-$4$ ANEC implies $y_{4B} \geq 0, y_{4F} \geq 0, y_{4V} \geq 0$. The expressions for the functions $f^{(4)}_{ij}(\tau_4)$ are given in appendix \ref{app:Moredetails}. For $\tau_4=2$, the bound is saturated by the free scalar, free fermion, and free vector theories.

From \eqref{eq:4D_analytic_bound}, one can also derive an upper bound on a linear combination of $y_{4B}, y_{4F}, y_{4V}$ as a function of $\tau_4$. We obtain
\be\label{eq:TTO4_analytic_bound}
h_B(\tau_4) y_{4B}+h_F(\tau_4) y_{4F} + h_V(\tau_4) y_{4V} \leq 1,
\ee
where
\be\label{eq:hfunc_TTO4_bound}
h_B(\tau_4) &= \frac{f^{(4)}_{11}(\tau_4)+f^{(4)}_{21}(\tau_4)+f^{(4)}_{31}(\tau_4)}{\sqrt{D_4(\tau_4)}}, \nn \\
h_F(\tau_4) &= \frac{f^{(4)}_{12}(\tau_4)+f^{(4)}_{22}(\tau_4)+f^{(4)}_{32}(\tau_4)}{\sqrt{D_4(\tau_4)}}, \nn \\
h_V(\tau_4) &= \frac{f^{(4)}_{13}(\tau_4)+f^{(4)}_{23}(\tau_4)+f^{(4)}_{33}(\tau_4)}{\sqrt{D_4(\tau_4)}}.
\ee
For $\tau_4=2$, the bound simply becomes $y_{4B}+y_{4F}+y_{4V} \leq 1$, and is again saturated by the free theories. Moreover, $h_B(\tau_4), h_F(\tau_4),h_V(\tau_4)$ are all increasing functions, and thus the bound on $y_4$ becomes stronger as we increase $\tau_4$. 

The bounds given above also apply to generic spin-$4$ operators, as long as we allow $y_{4B},y_{4F},y_{4V}$ to have arbitrary signs, and \eqref{eq:TTO4_analytic_bound} becomes
\be\label{eq:TTO4_analytic_bound_genericO4}
\frac{\sum_{i=1}^3 |A^{(4)}_i(\tau_4,y_4)|}{\sqrt{D_4(\tau_4)}}\leq 1,\qquad \text{(generic $\cO_4$)}.
\ee

Now, let us consider the bounds from polarizations with other $\SO(3)$ spins $\ell=0,1,2,3$. Repeating the same analysis, we obtain
\be\label{eq:4D_analytic_bound_lowerl}
\bpm
\frac{n_B}{120c} & 0 & 0  \\
0 & \frac{n_F}{20c} & 0 \\
0 & 0 & \frac{n_V}{10c} 
\epm& - \frac{A^{(0)}(\tau_4,y_4)^TA^{(0)}(\tau_4,y_4)}{D_0(\tau_4)} - \frac{A^{(1)}(\tau_4,y_4)^TA^{(1)}(\tau_4,y_4)}{D_1(\tau_4)} \succeq 0, \nn \\
\bpm
\frac{n_B}{120c} & 0 & 0  \\
0 & \frac{n_F}{20c} & 0 \\
0 & 0 & \frac{n_V}{10c} 
\epm& - \frac{A^{(\ell)}(\tau_4,y_4)^TA^{(\ell)}(\tau_4,y_4)}{D_\ell(\tau_4)} \succeq 0, \quad \ell = 2,3,
\ee
where $A^{(\ell)}_i(\tau_4,y_4)=f^{(\ell)}_{i1}(\tau_4)y_{4B}+f^{(\ell)}_{i2}(\tau_4)y_{4F}+f^{(\ell)}_{i3}(\tau_4)y_{4V}$, and the expressions for $f^{(\ell)}_{ij}(\tau_4)$ and $D_{\ell}(\tau_4)$ are given in appendix \ref{app:Moredetails}. Note that one gets a stronger bound for $\ell=0,1$ due to the fact that $\<\cO_4,\ell=0|\wL[T](\oo,z)|\cO_4,\ell'=1\>$ vanishes. We also obtain bounds on $\frac{\l_{TT\cO_4}}{\sqrt{c_T}}$ for generic spin-4 operators that are independent of $\l_{TTT}$,\footnote{The bound from the polarizations with $\ell=0,1$ is simpler thanks to $A_{2}^{(0)}=A_{3}^{(0)}=A_{3}^{(1)}=0$ and $A_{2}^{(1)}=\frac{2}{\sqrt{3}}A_{1}^{(1)}$ (see appendix \ref{app:Moredetails}).}
\be\label{eq:TTO4_analytic_bound_genericO4_lowerl}
\frac{A^{(0)}_1(\tau_4,y_4)^2}{D_0(\tau_4)} + \frac{\p{A^{(1)}_1(\tau_4,y_4)+A^{(1)}_2(\tau_4,y_4)}^2}{D_1(\tau_4)} \leq 1, \nn \\
\frac{\sum_{i=1}^3 |A^{(\ell)}_i(\tau_4,y_4)|}{\sqrt{D_\ell(\tau_4)}}\leq 1,\quad \ell=2,3,\qquad \text{(generic $\cO_4$)}.
\ee

\begin{figure}
 \begin{minipage}[t]{0.41\linewidth}
        \centering
        \vspace{0pt}
        {\small \[
            \Delta_4=6.45
        \]}
        \vspace{-2mm}
        \includegraphics[width=0.9\linewidth]{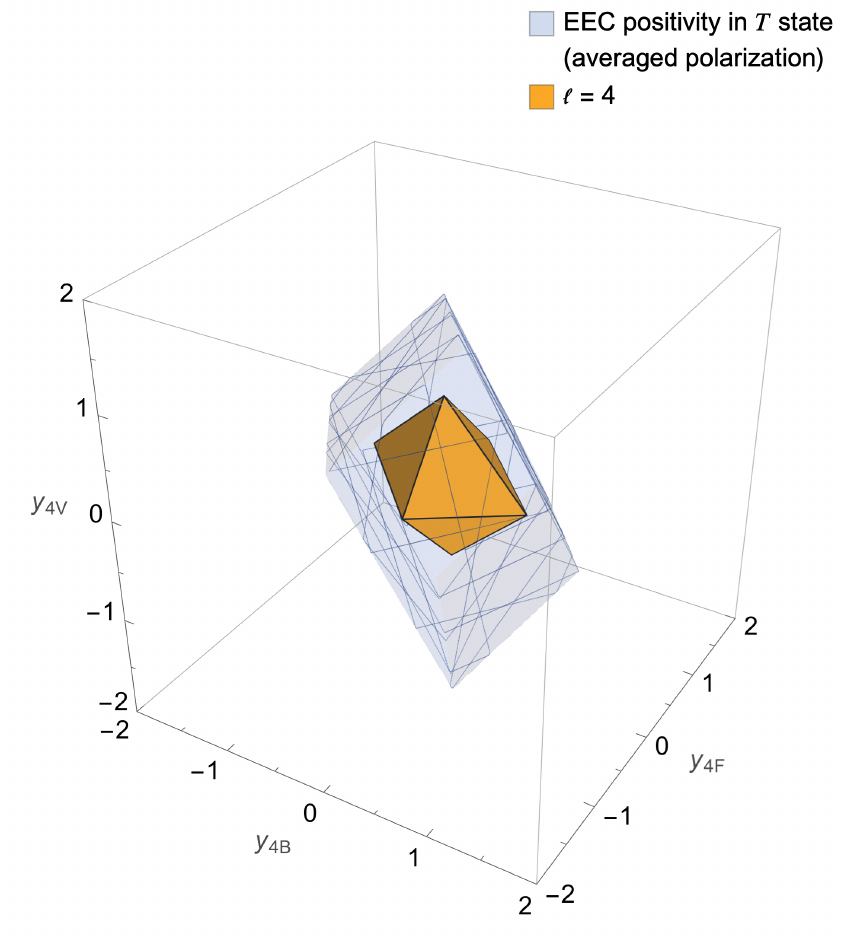}
    \end{minipage}
    \hspace{4mm}
    \begin{minipage}[t]{0.5\linewidth}
        \centering
        \vspace{0pt}
        {\small \[
          \Delta_4=36.15
        \]}
        \vspace{-2mm}
        \includegraphics[width=0.9\linewidth]{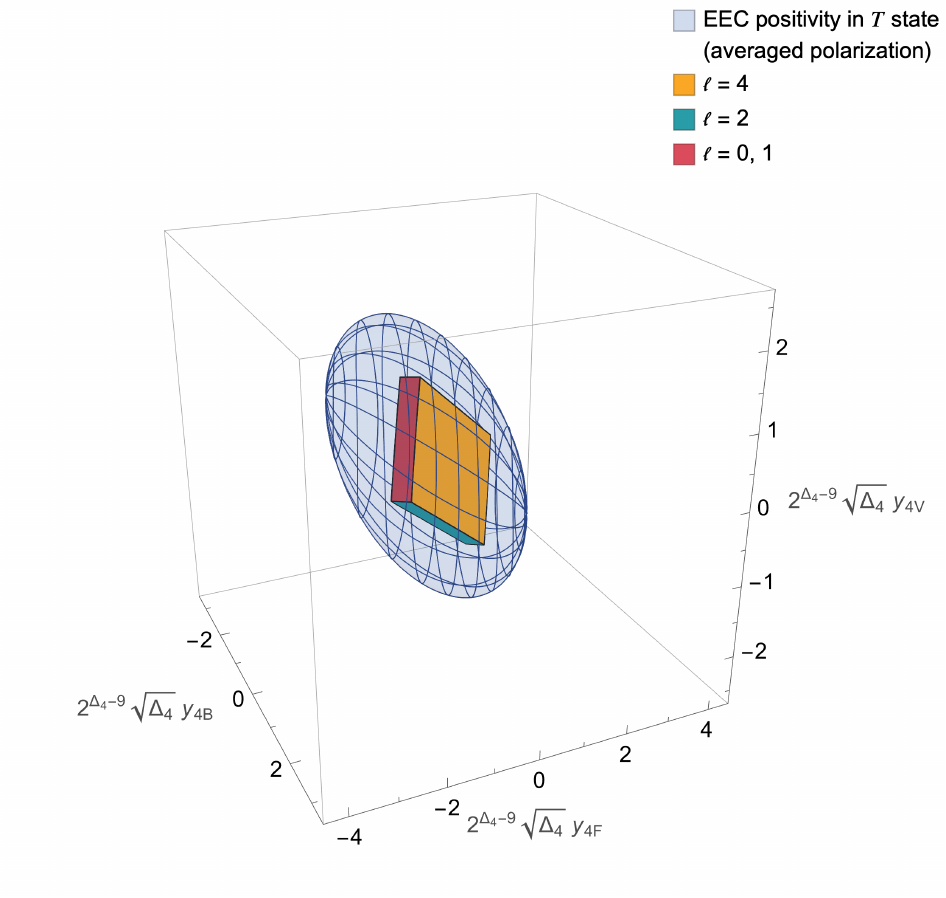}
    \end{minipage}
    \caption{Bounds on $\frac{\l_{TT\cO_4}}{\sqrt{c_T}}$ in 4d CFTs for $\De_4=6.45$ (left) and $\De_4=36.15$ (right). The inner, opaque regions are from the analytic bounds given in \eqref{eq:TTO4_analytic_bound_genericO4} and \eqref{eq:TTO4_analytic_bound_genericO4_lowerl}, and the colors of the faces correspond to the $\SO(3)$ spin $\ell$ of the polarization that gives the bound (the face with $\ell=0,1$ is from the first line of \eqref{eq:TTO4_analytic_bound_genericO4_lowerl}). The outer, semi-transparent regions are the bounds of \cite{Belin:2026wkc}, rewritten in terms of $y_{4B},y_{4F},y_{4V}$. We observe that our bounds from considering the one-point function of $\cE$ in a general superposition of $T$ and $\cO_4$ states are stronger than the ones in \cite{Belin:2026wkc}, which were obtained from imposing positivity of $\<T|\cE \cE|T\>$ in an unpolarized state. For the plot on the right, we have additionally rescaled the OPE coefficients by their expected large-$\De_4$ behavior.}
    \label{fig:Comparisons_4D}
\end{figure}

These inequalities give universal upper bounds on $\frac{\l_{TT\cO_4}}{\sqrt{c_T}}$ for a generic spin-$4$ operator. Recently, \cite{Belin:2026wkc} also obtained such bounds by considering $\<T|\cE \cE|T\>$ where the polarization of the external $T$ is averaged over. In figure \ref{fig:Comparisons_4D}, we show the comparison between our bound and the bound in \cite{Belin:2026wkc} for two different values of $\Delta_4=\tau_4+4$. Note that for the larger value $\De_4=36.15$, we additionally rescale $y_{4B},y_{4F},y_{4V}$ by their expected large-$\De_4$ behavior. This follows from expanding the functions in \eqref{eq:TTO4_analytic_bound} and \eqref{eq:TTO4_analytic_bound_genericO4_lowerl} in the $\tau_4 \to \oo$ limit, which gives\footnote{Rewriting $y_{4B},y_{4F},y_{4V}$ in terms of the embedding space OPE coefficients $\l^{(i)}_{TT\cO_4}$, this asymptotic behavior implies $\frac{|\l^{(i)}_{TT\cO_4}\sin(\tfrac{\pi\De_4}{2})|}{\sqrt{c_T}} \leq \# 2^{-\De_4}\De_4^9$ in the $\De_4\to \oo$ limit.}
\be
|y_{4B,4F,4V}|\leq  \# 2^{-\tau_4}\tau_4^{-\frac{1}{2}}\p{1+O(\tau_4^{-1})},\qquad \tau_4 \to \oo,
\ee
where $\#$ are $O(1)$ constants that can be obtained from the explicit expressions given in appendix \ref{app:Moredetails}. We also find that for large $\tau_4$, bounds from polarizations with $\ell=0,2,4$ dominate, where each of them gives the strongest bound in a certain direction in the $(y_{4B}, y_{4F}, y_{4V})$-space. Additionally, the bounds in \eqref{eq:TTO4_analytic_bound_genericO4} and \eqref{eq:TTO4_analytic_bound_genericO4_lowerl} do not place constraints on operators with $\tau_4=8,10,12,\ldots$.

From figure \ref{fig:Comparisons_4D}, one can see that our bounds are stronger than the ones obtained in \cite{Belin:2026wkc} using the positivity of the energy-energy correlator (EEC). Note that the constraints from EEC positivity, if used in the same state, are strictly stronger than the ANEC constraints. The observation here is that considering the ANEC in a more complicated state (linear combination of $|T\>$ and $|\cO_4\>$ with general polarizations) can give stronger results than considering EEC positivity in a simple state ($|T\>$ with averaged polarization). A similar observation was also made for the scalar state when comparing the ANEC bound in a general combination of $|T\>$ and $|\phi\>$ \cite{Cordova:2017zej} with the EEC positivity bound in the state $|\phi\>$ \cite{Mecaj:2025ecl}. Of course, we expect to get more powerful constraints by considering EEC positivity in $|T\>$ and $|\cO_4\>$ states with general polarizations, of which our system is a subsystem. It would be very interesting to explore this.

Recall that the analytic bounds come from considering special polarizations for the $\cO_4$ operator. Therefore, they can be further improved if we consider the most general polarizations and solve the corresponding SDP numerically following the approach described in section \ref{sec:Positive_matrices}. We perform this analysis in appendix \ref{app:Comparisons_4D_withSDP}. For the $\De_4=36.15$ case, the allowed region from the numerical computation has about half the volume of the region allowed by the analytic bounds.

Finally, the bounds can also be generalized to include all the spin-4 operators. Using the same argument as above, one can show that for $\cO_4 \neq \cO_4'$, both $\<\cO_4,\ell | \wL[T](\oo,z)| \cO_4',\ell\>$ and $\<\cO_4,\ell=0 | \wL[T](\oo,z)| \cO_4',\ell'=1\>$ vanish. As a result, \eqref{eq:4D_analytic_bound} and \eqref{eq:4D_analytic_bound_lowerl} can be generalized to
\be\label{eq:4D_analytic_bound_allO4}
\bpm
\frac{n_B}{120c} & 0 & 0  \\
0 & \frac{n_F}{20c} & 0 \\
0 & 0 & \frac{n_V}{10c} 
\epm& - \sum_{\cO_4}\p{\frac{A^{(0)}(\tau_4,y_4)^TA^{(0)}(\tau_4,y_4)}{D_0(\tau_4)} + \frac{A^{(1)}(\tau_4,y_4)^TA^{(1)}(\tau_4,y_4)}{D_1(\tau_4)}}  \succeq 0, \nn \\
\bpm
\frac{n_B}{120c} & 0 & 0  \\
0 & \frac{n_F}{20c} & 0 \\
0 & 0 & \frac{n_V}{10c} 
\epm& - \sum_{\cO_4}\frac{A^{(\ell)}(\tau_4,y_4)^TA^{(\ell)}(\tau_4,y_4)}{D_\ell(\tau_4)} \succeq 0,\quad \ell=2,3,4.
\ee
When considering their diagonal entries, these bounds imply\footnote{For $\ell=0,1$, one also has a stronger bound $\sum_{\cO_4} \p{\frac{A^{(0)}_1(\tau_4,y_4)^2}{D_0(\tau_4)}+\frac{A^{(1)}_1(\tau_4,y_4)^2}{D_1(\tau_4)}} \leq \frac{n_B}{120c}$.}
\be\label{eq:4d_sum_bound_diag}
\sum_{\cO_4} \frac{A^{(\ell)}_1(\tau_4,y_4)^2}{D_\ell(\tau_4)} \leq \frac{n_B}{120c},\qquad
\sum_{\cO_4} \frac{A^{(\ell)}_2(\tau_4,y_4)^2}{D_\ell(\tau_4)} \leq \frac{n_F}{20c},\qquad
\sum_{\cO_4} \frac{A^{(\ell)}_3(\tau_4,y_4)^2}{D_\ell(\tau_4)} \leq \frac{n_V}{10c},
\ee
for $\ell=0,\ldots, 4$. Moreover, the bounds \eqref{eq:TTO4_analytic_bound_genericO4} and \eqref{eq:TTO4_analytic_bound_genericO4_lowerl} can be generalized to
\be\label{eq:4d_sum_bound_signs}
\sum_{\cO_4} \left(\frac{A^{(0)}_1(\tau_4,y_4)^2}{D_0(\tau_4)}  + \frac{\p{A^{(1)}_1(\tau_4,y_4)+A^{(1)}_2(\tau_4,y_4)}^2}{D_1(\tau_4)}\right) \leq 1, \nn \\
\sum_{\cO_4} \frac{\p{\sum_{i=1}^{3}s_i\,A^{(\ell)}_i(\tau_4,y_4)}^2}{D_\ell(\tau_4)} \leq 1,\quad s_1,s_2,s_3=\pm 1,\quad \ell=2,3,4,
\ee
where the signs $s_i$ are the same for all the operators in the sum. Note that the left-hand side is a sum of $\frac{\l_{TT\cO_4}^2}{c_T}$ over all the spin-4 operators of the theory. As discussed in \cite{Belin:2026wkc}, for holographic CFTs, bounds of this type can be interpreted as species bounds in the bulk. The ANEC bound \eqref{eq:4d_sum_bound_signs} gives a sharp version of such a bound for spin-4 operators.

\subsection{Numerical bounds}

\begin{figure}
	\centering
	\begin{overpic}[scale=0.65]{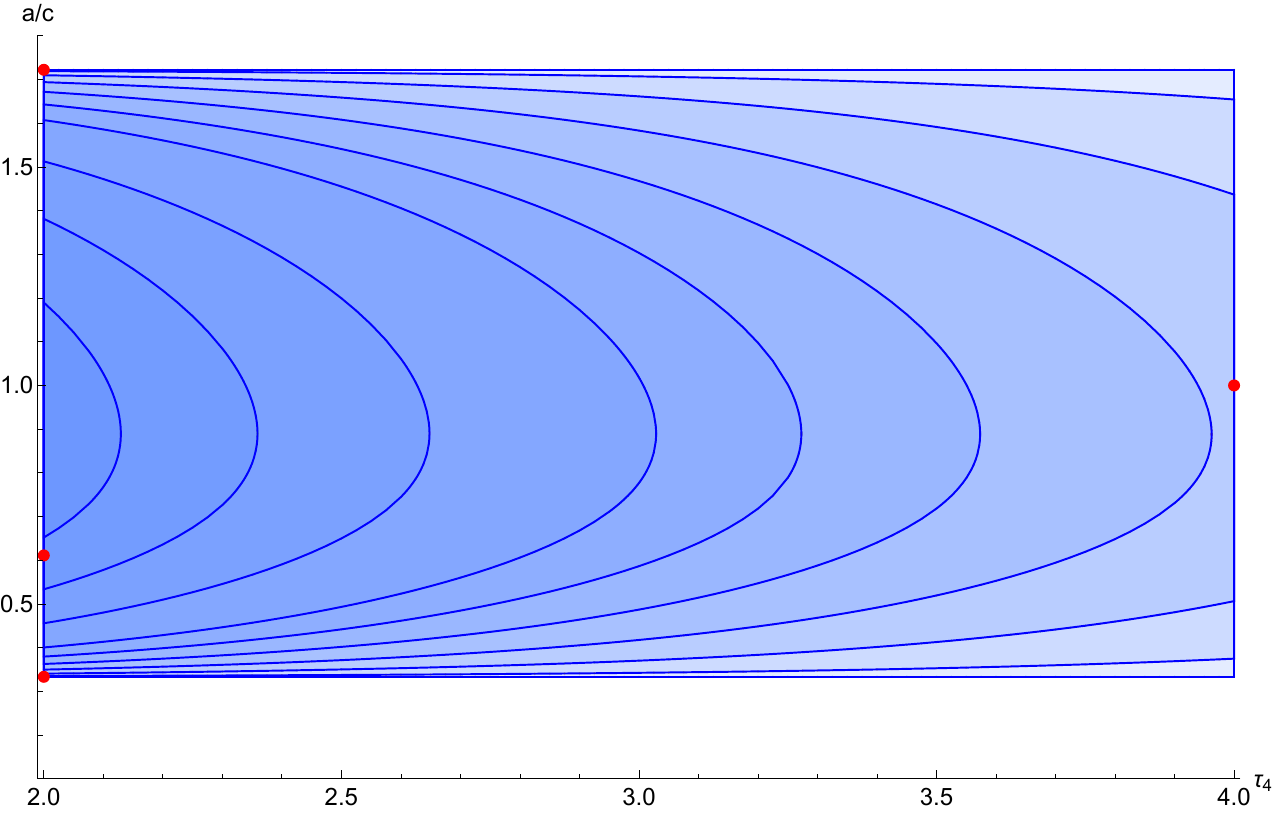}
        \put(4.1,59){\scriptsize FV}
        \put(4.1,19.5){\scriptsize FF}
        \put(4.1,8.5){\scriptsize FS}
        \put(98,33){\scriptsize MFT}
    \end{overpic}
	\caption{Bounds on $\frac{a}{c}$ as a function of the leading spin-$4$ twist $\tau_4$ for 4d CFTs. The different allowed regions correspond to different $y^{\text{min}}_{4}=\{0,0.025,0.05,0.075,0.1,0.125,0.15,0.2,0.25,0.3\}$. There is no allowed region for $y^{\text{min}}_{4} > \frac{1}{3}$. The red dots represent the free scalar (FS), the free fermion (FF), the free vector (FV), and the mean field theory (MFT). Points at $\tau_4=4$ are disallowed for any $y^{\text{min}}_{4}>0$.}
	\label{fig:4D_aoverc_vs_tau4}
\end{figure}

Let us now show the numerical bounds obtained by solving the SDP \eqref{eq:4D_SDP_problem}. We will focus on how the Hofman-Maldacena bound on $\frac{a}{c}$ gets refined as one changes $\tau_4$ and $\l_{TT\cO_4}$. As in the 3d case, we impose the additional assumptions $y_{4B} \geq y^{\text{min}}_{4}, y_{4F} \geq y^{\text{min}}_{4}, y_{4V} \geq y^{\text{min}}_{4}$ in \eqref{eq:4D_SDP_problem}, and figure \ref{fig:4D_aoverc_vs_tau4} shows the resulting bound on $\frac{a}{c}$ as a function of $\tau_4$ for different values of $y^{\text{min}}_{4}$. Again, for any $\tau_4$ above the unitarity bound and $y^{\text{min}}_{4}>0$, the bound on $\frac{a}{c}$ gets stronger and excludes the extremal values saturated by the free scalar and the free vector. We find that for $y^{\text{min}}_{4}> \frac{1}{3}$, there is no allowed value for $\frac{a}{c}$, which is consistent with the analytic bound \eqref{eq:TTO4_analytic_bound}.

As in 3d, for $\tau_4=4$ we find that the change-of-basis matrix between the embedding space coefficients $\l_{TT\cO_4}/\sqrt{c}$ and $y_{4B}, y_{4F}, y_{4V}$ becomes degenerate. It turns out that the degenerate matrix leads to a condition $m_B y_{4B} + m_F y_{4F} + m_V y_{4V}=0$, where $m_B, m_F, m_V$ are all positive. Hence, the spin-$4$ ANEC implies that we must have  $y_{4B}=y_{4F}=y_{4V}=0$ at $\tau_4=4$. This is consistent with the stress tensor MFT which has vanishing $y_{4B}, y_{4F}, y_{4V}$ and $\frac{a}{c}=1$. As a result, the points at $\tau_4=4$ in figure \ref{fig:4D_aoverc_vs_tau4} are all disallowed for $y^{\text{min}}_{4}>0$.

\begin{figure}
	\centering
	\begin{overpic}[scale=0.65]{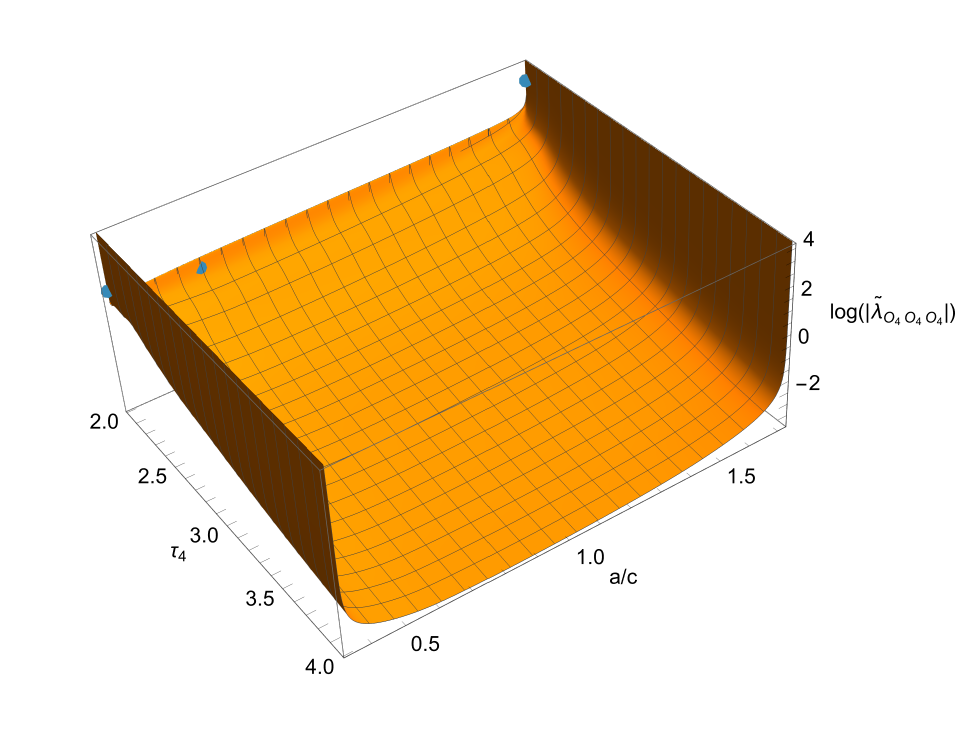}
        \put(49,65.8){\scriptsize FV}
        \put(18.5,53){\scriptsize FF}
        \put(5,46){\scriptsize FS}
    \end{overpic}
	\caption{Lower bound on $\log(|\tilde{\l}_{\cO_4\cO_4\cO_4}|)$ as a function of $\tau_4$ and $\frac{a}{c}$ for general 4d CFTs. The points above the surface are allowed, with $|\tilde{\l}_{\cO_4\cO_4\cO_4}|$ defined in \eqref{eq:4D_lambdaO4_definition}. The three blue dots represent the free theory values. For $\tau_4>2$, the lower bound goes to infinity as $\frac{a}{c}$ approaches the extremal values $\frac{1}{3}, \frac{31}{18}$. For $\tau_4=2$, the lower bound at $\frac{a}{c}=\frac{11}{18}$ is saturated by the free Dirac fermion theory (FF). However, we find that the lower bounds at $\frac{a}{c}=\frac{1}{3}$ and $\frac{a}{c}=\frac{31}{18}$ are not saturated by the free scalar (FS) and the free vector (FV).}
	\label{fig:O4Bound_4D}
\end{figure}

We can also derive lower bounds on the $\l_{\cO_4\cO_4\cO_4}$ coefficients using the same method as in the 3d case. More precisely, for 4d we consider the lower bound on $|\tilde{\l}_{\cO_4\cO_4\cO_4}|$ defined by
\be\label{eq:4D_lambdaO4_definition}
|\tilde{\l}_{\cO_4\cO_4\cO_4}| \equiv \sqrt{c} \max(|\l^{(i)}_{\cO_4\cO_4\cO_4}|),
\ee
which differs from the 3d definition \eqref{eq:3D_lambdaO4_definition} in the normalization factor $\sqrt{c}$. The result for the lower bound (in log scale) as a function of $\tau_4$ and $\frac{a}{c}$ is shown in figure \ref{fig:O4Bound_4D}.

For $\tau_4>2$, we again observe that the lower bound diverges as one approaches the extremal values of $\frac{a}{c}$, suggesting that they can only be achieved at infinite $c_T$ for $\tau_4>2$. For $\tau_4=2$, we find that the free Dirac fermion, which has $|\tilde{\l}_{\cO_4\cO_4\cO_4}|_F=\frac{18}{\sqrt{35}} \approx 3.04$, saturates the lower bound at $\frac{a}{c}=\frac{11}{18}$. However, the free scalar and the free vector, which have $|\tilde{\l}_{\cO_4\cO_4\cO_4}|_B=\frac{1152\sqrt{\frac{6}{7}}}{175} \approx 6.09$ and $|\tilde{\l}_{\cO_4\cO_4\cO_4}|_V=\frac{864\sqrt{\frac{2}{35}}}{7} \approx 29.5$ respectively, do not saturate the lower bounds at $\frac{a}{c}=\frac{1}{3}$ and $\frac{a}{c}=\frac{31}{18}$. The extremal solutions of $\vec \l$ given by \eqref{eq:OPE_ratios} at these points can be extracted from \texttt{SDPB}, and we find that they agree with those of the free scalar and the free vector except for their $\sqrt{c}\l_{\cO_4\cO_4\cO_4}$ components. Furthermore, the corresponding spin-$4$ ANEC matrices $M^{(\cE_4)}_{m}$ which do not get contributions from the $|T\>$ state (i.e., $m=3,4$) have non-vanishing diagonal entries, while for the free scalar and the free vector they vanish. Nevertheless, these extremal solutions at $\tau_4=2$ are not physical since they would not satisfy the higher-spin Ward identity for $\cO_4$ \cite{Alba:2013yda,Alba:2015upa}.

Finally, the surface shown in figure \ref{fig:O4Bound_4D} has its minimum at $\tau_4=4$ and $\frac{a}{c}\approx 0.83$, which implies that any 4d CFT must obey
\be
|\tilde{\l}_{\cO_4\cO_4\cO_4}| \geq 0.0325.
\ee

\section{Discussion}\label{sec:discussion}

In this paper, we studied bounds on 3d and 4d CFTs by imposing the ANEC and the spin-$4$ ANEC in a general linear combination of states created by the stress tensor $T$ and the leading spin-$4$ operator $\cO_4$. We computed the matrix elements of the light-transformed operators $\wL[T], \wL[\cO_4]$ in $T$ and $\cO_4$ states. By picking a basis for the Lorentz representations of the external operators, we turned these matrix elements into positive semidefinite matrices. Using the positive matrices, we derived both analytic and numerical bounds on $\frac{\l_{TTT}}{c_T}$ as a function of $\tau_4$ and $\frac{\l_{TT\cO_4}}{\sqrt{c_T}}$ for 3d and 4d CFTs, from which one can also get upper bounds on $\frac{\l_{TT\cO_4}}{\sqrt{c_T}}$. The bounds are stronger than the Hofman-Maldacena bounds for interacting CFTs whose $\tau_4$ and $\frac{\l_{TT\cO_4}}{\sqrt{c_T}}$ differ from free theory values. The analytic upper bounds on $\frac{\l_{TT\cO_4}}{\sqrt{c_T}}$ hold for any spin-4 operator, not just the leading one. We further derived bounds on the sum of $\frac{\l_{TT\cO_4}^2}{c_T}$ over all the spin-4 operators, which can be interpreted as species bounds in holographic CFTs. Finally, we obtained universal lower bounds on $\sqrt{c_T}\l_{\cO_4\cO_4\cO_4}$ as a function of $\tau_4$ and $\frac{\l_{TTT}}{c_T}$.

As mentioned earlier, it would be nice to make a more concrete comparison between our 3d bounds and the results from the 3d stress tensor bootstrap \cite{Dymarsky:2017yzx}. In particular, we expect that our assumption on the minimum of $\frac{\l_{TT\cO_4}}{\sqrt{c_T}}$ can be replaced by assumptions on $\De_4'$ and $c_T$. In 4d, the abelian current bootstrap was recently studied in \cite{Karateev:2025sjw}. Extending that analysis to the stress tensor would allow a similar comparison with our bounds on 4d CFTs.

In obtaining the universal lower bounds on $\l_{\cO_4\cO_4\cO_4}$ OPE coefficients, the spin-$4$ ANEC played a crucial role. In the usual four-point bootstrap, one typically needs extra assumptions to isolate the operator in order to get lower bounds on its OPE coefficients. Here, this assumption is essentially from the spin-$4$ ANEC, whose proof requires $\cO_4$ to be the leading spin-$4$ operator isolated from others. It would be interesting to see what kind of assumption is needed in the $\<\cO_4\cO_4\cO_4\cO_4\>$ bootstrap in order to reproduce the spin-$4$ ANEC bounds. More ambitiously, one can consider a mixed correlator bootstrap for $T$ and $\cO_4$, and compare the result with figures \ref{fig:O4Bound_3D} and \ref{fig:O4Bound_4D}.

Thanks to recent developments in the numerical bootstrap, it has become feasible to obtain OPE coefficients involving the stress tensor in actual non-perturbative CFTs. For example, the $\l_{TTT}$ coefficients of the 3d Ising and $\mathrm{O}(2)$ CFTs were computed in \cite{Chang:2024whx} and \cite{Dommes:2026bzg}, respectively. The $\l_{TT\cO_4}$ coefficients for the 3d Ising CFT were also obtained from the extremal functional method in \cite{Chang:2026rut}. We observed that the 3d Ising CFT lies close to the boundary of the allowed region in the $(\frac{\l_{TTT}}{c_T},\frac{\l_{TT\cO_4}}{\sqrt{c_T}},\tau_4)$-space. We have also tested that the subleading spin-$4$ operators in the extremal spectrum obey the bounds on the sum of $\frac{\l_{TT\cO_4}^2}{c_T}$ over all parity-even spin-4 operators. It would be interesting to perform the same check for other non-perturbative CFTs such as the $\mathrm{O}(2)$ CFT. Potentially, by adding $\cO_4$ as an external operator in the bootstrap system, one can also obtain $\l_{\cO_4\cO_4\cO_4}$, which can be compared with our lower bound. One could also try to compute these coefficients using the fuzzy sphere regularization \cite{Zhu:2022gjc, Hu:2023xak}.

We have observed that our bounds are stronger than the EEC positivity bounds in the stress tensor state with averaged polarization. This suggests that considering more general states can be more powerful than adding another ANEC operator in certain cases. However, more generally one can consider a system of two-point event shapes where the detector and the states can both come from $T$ and $\cO_4$, of which our system will be a subsystem. A natural question is how much this larger system can strengthen our bounds. Combined with the stress tensor bootstrap, can this system help us identify or improve the features observed in the space of 3d CFTs \cite{Erramilli:2026ykj}?

We expect to obtain similar bounds for 4d $\cN=1$ SCFTs by including the R-symmetry current in the system. It would be interesting to compare the more refined bound on $\frac{a}{c}$ with the theories found in \cite{Cho:2024civ}, and see if any of them is close to saturating the bound.

Finally, another interesting question is whether one can obtain useful bounds on CFT data using the continuous-spin ANEC \cite{Kravchuk:2018htv}.

\section*{Acknowledgements}
We thank José Calderón-Infante, Rajeev S. Erramilli, Petr Kravchuk, Yue-Zhou Li, Grégoire Mathys, Ian Moult, Toshiki Onagi, David Simmons-Duffin, Ning Su, Balt van Rees, and Yuan Xin for helpful discussions. This work is supported by the Simons Collaboration on Global Categorical Symmetries and the US Department of Energy Grant 5-29073. CHC is supported by a Kadanoff fellowship at the University of Chicago. This work was completed in part with resources provided by the University of Chicago’s Research Computing Center.

We acknowledge using GPT-6 Sol and Claude Opus 5.5 for verifying the calculations and for minor edits of the manuscript. Claude Fable 5.2 was also used to create figures \ref{fig:Ising_slices}, \ref{fig:Comparisons_4D}, \ref{fig:Comparisons_4D_exact}, \ref{fig:Sections_4D_exact}, prepare the ancillary file, and find the analytic bounds \eqref{eq:x4_generic_bound_lowerm}, \eqref{eq:3d_sum_bound}, \eqref{eq:3d_sum_bound_simple}, \eqref{eq:4D_analytic_bound_lowerl}, \eqref{eq:TTO4_analytic_bound_genericO4_lowerl},  \eqref{eq:4D_analytic_bound_allO4}, and \eqref{eq:4d_sum_bound_signs}. The authors take full responsibility for the scientific content of the paper.

\newpage

\appendix

\section{Ancillary file}\label{app:ancillary}

The ancillary file \texttt{ANEC\_spin4\_Data.m} contains the following variables:
\begin{itemize}
\item \texttt{ThreePtStructures4D[O1,O3,O2]}: the independent three-point structures of $\<\cO_1\cO_3\cO_2\>$ in 4d, where \texttt{O1},  \texttt{O2},  \texttt{O3} are either $\texttt{"T"}$ or $\texttt{"O4"}$, corresponding to the stress tensor and the leading spin-$4$ operator, respectively. The structures are given as a list of $\{\l^{(i)}, T^{(i)}\}$, where $\l^{(i)}$ is the OPE coefficient, and $T^{(i)}$ is the corresponding embedding space structure, such that the three-point function is $\<\cO_1\cO_3\cO_2\> = \sum_i \l^{(i)}T^{(i)}$. For $\<TTT\>$ and $\<\cO_4 T \cO_4\>$, their Ward identities are given separately by \texttt{WardIdentities4D}. Additionally, \texttt{aAnomaly4D} gives the $a$-anomaly in terms of the $\l_{TTT}$ coefficients, and the replacement rules \texttt{ToPaperVariables4D} and \texttt{ToYVariables4D} convert the coefficients $\l_{TTT}$ and $\l_{TT\cO_4}$ to the convention used in the paper.
\item \texttt{ThreePtStructures3D[O1,O3,O2]["Peven"]} and \texttt{ThreePtStructures3D[O1,O3,O2]["Podd"]}: the independent three-point structures of $\<\cO_1\cO_3\cO_2\>$ in 3d, in the same format. The parity-even and parity-odd structures are given separately. The Ward identities are given by \texttt{WardIdentities3D}. The replacement rules that convert the coefficients $\l_{TTT}$ and $\l_{TT\cO_4}$ to the convention of this paper are given by \texttt{ToPaperVariables3D} and \texttt{ToXVariables3D}.
\item \texttt{OnePtEC3D[O1,O3,O2]} and \texttt{OnePtEC4D[O1,O3,O2]}: expressions for the one-point function $\<\cO_1(p,z_1)|\wL[\cO_3](\oo,z_3)|\cO_2(p,z_2)\>$ in 3d and 4d.
\item \texttt{PositiveMatrix4D["T"][m]} and \texttt{PositiveMatrix4D["O4"][m]}: expressions for the 4d matrices $M^{(\cE)}_{m}$ and $M^{(\cE_4)}_{m}$ described in section \ref{sec:Positive_matrices}, where $m=0,1,\ldots,4$ is the associated $\SO(2)$ charge. Each entry of the matrix is given as a list $\{\vec{v}_{ij},c_{ij}\}$ (see \eqref{eq:Mij_eq}). The list of independent OPE coefficients $\vec \l$ is given by \texttt{IndependentOPECoeffs4D}. Note that we assume $c=1$ for the 4d positive matrices. The rows and columns are ordered as in \eqref{eq:GTbasis_spin4}, with $k=4-m,\ldots,0$, followed by the stress tensor state for $m=0,1,2$.
\item \texttt{PositiveMatrix3D["T"]} and \texttt{PositiveMatrix3D["O4"]}: expressions for the 3d matrices $M^{(\cE)}_{\text{3d}}$ and $M^{(\cE_4)}_{\text{3d}}$. The form of the matrices is similar to the 4d case. The independent OPE coefficients $\vec \l_{\textrm{3d}}$ are given by \texttt{IndependentOPECoeffs3D}. We assume $c_T/c_B=1$ for the 3d positive matrices.
\item \texttt{FreeOPECoeffs3D[theory]} and \texttt{FreeOPECoeffs4D[theory]}: replacement rules giving the values of the OPE coefficients for free theories in 3d and 4d. In the 3d case, \texttt{theory} can be \texttt{"Scalar"} or \texttt{"MajoranaFermion"}. In the 4d case, \texttt{theory} can be \texttt{"Scalar"}, \texttt{"DiracFermion"} or \texttt{"Vector"}.
\end{itemize}

\section{More details on the computation}\label{app:Moredetails}
In this appendix, we explain how to compute the light transform and Fourier transform for parity-odd structures in 3d. We also give the expressions for the functions appearing in the analytic bounds in sections \ref{sec:analytic_3d} and \ref{sec:analyic_4d}.
\paragraph{Computing $\<\cO_1|\wL[\cO_3]|\cO_2\>$ for parity-odd structures} For parity-odd structures, since $\e(X_1,X_2,X_3,Z_1,Z_3)$ and $\e(X_1,X_2,X_3,Z_2,Z_3)$ are also invariant under $X_3 \to Z_3-\a X_3,Z_3 \to -X_3$, their light transform integrals reduce to the parity-even case \eqref{eq:Lint_parityeven}. So, one just has to consider the structures with $\e(X_1,X_2,X_3,Z_1,Z_2)$. Under $X_3 \to Z_3-\a X_3,Z_3 \to -X_3$, we have
\be\label{eq:eps12_shiftinalpha}
\e(X_1,X_2,X_3,Z_1,Z_2) \to \e(X_1,X_2,Z_3,Z_1,Z_2) - \a \e(X_1,X_2,X_3,Z_1,Z_2).
\ee
Just like the parity-even case, 3d parity-odd structures in the embedding space also satisfy additional linear relations \cite{Costa:2011mg},
\be\label{eq:eps_relation1}
0&=X_{12}\e(X_1,X_2,Z_1,Z_2,Z_3) + \p{\frac{X_1\.Z_3}{X_{13}}+\frac{X_2\.Z_3}{X_{23}}}\e_{12}+\frac{X_{12}}{X_{13}X_{23}}\p{V_1\e_{23}+V_2 \e_{13}}, \nn \\
0&=X_{13}\e(X_1,X_3,Z_1,Z_2,Z_3) + \p{\frac{X_1\.Z_2}{X_{12}}+\frac{X_3\.Z_2}{X_{23}}}\e_{13}+\frac{X_{13}}{X_{12}X_{23}}\p{V_1\e_{23}-V_3 \e_{12}},  \nn \\
0&=X_{23}\e(X_2,X_3,Z_1,Z_2,Z_3) + \p{\frac{X_2\.Z_1}{X_{12}}+\frac{X_3\.Z_1}{X_{13}}}\e_{23}-\frac{X_{23}}{X_{12}X_{13}}\p{V_3\e_{12}+V_2 \e_{13}}, \nn \\
0&=V_1^2\e_{23}+(H_{12}+V_1 V_2)\e_{13}-(H_{13}+V_1 V_3)\e_{12}, \nn \\
0&=V_2^2\e_{13}+(H_{23}+V_2 V_3)\e_{12}+(H_{12}+V_1 V_2)\e_{23}, \nn \\
0&=V_3^2\e_{12}-(H_{13}+V_1 V_3)\e_{23}+(H_{23}+V_2 V_3)\e_{13},
\ee
where $\e_{ij}=X_{ij}\e(X_1,X_2,X_3,Z_i,Z_j)$.

We can use the above relations to write both $\e(X_1,X_2,Z_3,Z_1,Z_2)$ and $\e(X_1,X_2,X_3,Z_1,Z_2)$ in \eqref{eq:eps12_shiftinalpha} in terms of $\e_{13}$ and $\e_{23}$. Additionally, since $X_{i3} \to -2X_i\.Z_3-X_{i3}\a$ after $X_3 \to Z_3-\a X_3,Z_3 \to -X_3$, by using $\a=\frac{2X_i\.Z_3+X_{i3}\a}{X_{i3}}-\frac{2X_i\.Z_3}{X_{i3}}$, we can write the integrand for the light transform of structures involving $\e_{12}$ as a linear combination of the integrands appearing in \eqref{eq:Lint_parityeven} with shifted quantum numbers. This allows us to evaluate the integral using \eqref{eq:Lint_parityeven}. Our final result is given by
{\small \be\label{eq:Lint_parityodd}
&\wL\left[\frac{V_1^{m_1}V_2^{m_2}\e_{12}}{X_{12}^{\frac{1+\bar\tau_1+\bar\tau_2-\De_\f}{2}}X_{13}^{\frac{1+\bar\tau_1+\De_\f-\bar\tau_2}{2}}X_{23}^{\frac{1+\bar\tau_2+\De_\f-\bar\tau_1}{2}}}\right] \nn \\
=&-2\pi i \frac{e^{i\pi\bar \tau_1}2^{1-\De_\f}\G(\De_\f-1)}{\G(\tfrac{1+\De_\f+\tau'_1-\tau'_2}{2})\G(\tfrac{1+\De_\f+\tau'_2-\tau'_1}{2})}\frac{(-V_3)^{-1-\De_\f}(-V_1)^{m_1}(-V_2)^{m_2}}{X_{13}^{\frac{1+\bar \tau_1 + 2-\De_\f - \bar \tau_2}{2}}X_{23}^{\frac{1+\bar \tau_2 + 2-\De_\f - \bar \tau_1}{2}}(-X_{12})^{\frac{1+\bar \tau_1+\bar \tau_2-2+\De_\f}{2}}} \nn \\
\times& \Bigg(\tfrac{-1+\De_\f+\tau'_2-\tau'_1}{2}\e_{13}\Big((2V_2V_3+H_{23})F_2(\De_\f-1,-m_1,-m_2,\tfrac{1+\De_\f+\tau'_1-\tau'_2}{2},\tfrac{-1+\De_\f+\tau'_2-\tau'_1}{2};\tfrac{H_{13}}{-2V_1V_3},\tfrac{H_{23}}{-2V_2V_3}) \nn \\
&\qquad\qquad\qquad\qquad -V_2 V_3 F_2(\De_\f-1,-m_1,-m_2-1,\tfrac{1+\De_\f+\tau'_1-\tau'_2}{2},\tfrac{-1+\De_\f+\tau'_2-\tau'_1}{2};\tfrac{H_{13}}{-2V_1V_3},\tfrac{H_{23}}{-2V_2V_3})\Big) \nn \\
&+ \tfrac{-1+\De_\f+\tau'_1-\tau'_2}{2}\e_{23} \Big((2V_1V_3+H_{13})F_2(\De_\f-1,-m_1,-m_2,\tfrac{-1+\De_\f+\tau'_1-\tau'_2}{2},\tfrac{1+\De_\f+\tau'_2-\tau'_1}{2};\tfrac{H_{13}}{-2V_1V_3},\tfrac{H_{23}}{-2V_2V_3}) \nn \\
&\qquad\qquad\qquad\qquad -V_1 V_3 F_2(\De_\f-1,-m_1-1,-m_2,\tfrac{-1+\De_\f+\tau'_1-\tau'_2}{2},\tfrac{1+\De_\f+\tau'_2-\tau'_1}{2};\tfrac{H_{13}}{-2V_1V_3},\tfrac{H_{23}}{-2V_2V_3})\Big) \Bigg).
\ee}

Next, we discuss the Fourier transform. After bringing $\wL[\cO_3]$ to spatial infinity by choosing the conformal frame \eqref{eq:FT_frame}, we have
\be
\e(X_1,X_2,X_3,Z_i,Z_j) \to -\frac{1}{2}\e(x,z_i,z_j),
\ee
where the $\e$-tensor on the left-hand side is in the 5d embedding space, while the $\e$-tensor on the right-hand side is in 3d. By \eqref{eq:Lint_parityodd}, we see that all parity-odd structures after the light transform have either $\e_{13}$ or $\e_{23}$. The Fourier transform for structures with $\e_{13}$ is given by
\be
&\int d^dx\, e^{ip\.x} (-x^2)^{\frac{\l}{2}}(-x\.z_1)^{m_1} (-x\.z_2)^{m_2} (-x\.z_3)^{m_3} \e(x,z_1,z_3) \nn \\
&=\frac{2^{2+\lambda+d+M_{123}}e^{\frac{i\pi}{2}(1+\lambda+M_{123})}\pi^{\frac{d+2}{2}}(-p^2)^{-1-\frac{\l+d}{2}-M_{123}}(-p\.z_1)^{m_1}(-p\.z_2)^{m_2}(-p\.z_3)^{m_3}}{\G\p{-\frac{\l}{2}}\G\left(-\frac{\l+d}{2}-M_{123}\right)\G\left(1-\frac{\l+d}{2}-M_{123}\right)} \nn \\
&\times \Bigg[\e(p,z_1,z_3) \G(1-\tfrac{\l+d}{2}-M_{123})H_c(-m_1,-m_2,-m_3;-\tfrac{\l+d}{2}-M_{123};\z_{12},\z_{13},\z_{23}) \nn \\
&\quad +\p{\e(p,z_1,z_3)\z_{23}-\tfrac{(-p\.z_1)}{(-p\.z_2)}\e(p,z_2,z_3)\z_{13}}m_2\G(-\tfrac{\l+d}{2}-M_{123}) \nn \\
&\qquad \times H_c(-m_1,1-m_2,-m_3;1-\tfrac{\l+d}{2}-M_{123};\z_{12},\z_{13},\z_{23})\Bigg],
\ee
where $M_{123}=m_1+m_2+m_3$, and $\z_{ij}$ and $H_c$ are defined in \eqref{eq:zeta_def} and \eqref{eq:Hc_def}. The formula for structures with $\e_{23}$ can be obtained by applying $z_1 \leftrightarrow z_2, m_1 \leftrightarrow m_2$ to the above formula.

For the parity-odd structures, one also has to keep only the linearly independent structures after the Fourier transform, otherwise one can get spurious poles such as $\frac{1}{\De_T-3}$. To find the linear relations, we form a matrix with vanishing determinant,
\be
\mathrm{Det} 
\bpm
p\.v & z_1\.v & z_2\.v & z_3\.v  \\
p & z_1 & z_2 & z_3
\epm = 0,
\ee
where $v=p,z_1,z_2,z_3$. This leads to four linear relations. We can use two of them to remove $\e(z_1,z_2,z_3)$ and $\e(p,z_1,z_2)$, and we get a remaining relation 
\be
-2\e(p,z_2,z_3)(-p\.z_1)(1-\z_{13})\z_{13} + \e(p,z_1,z_3)(-p\.z_2)(-\z_{12}+\z_{13}+\z_{23}-2\z_{13}\z_{23}) = 0, 
\ee
and another one with $1\leftrightarrow 2$ permutation. The consistency between the two relations is ensured by the vanishing determinant $\mathrm{Det}(v_i\.v_j)$, where $v_i,v_j = p,z_1,z_2,z_3$. The linearly independent parity-odd monomials are given by all the Lorentz-invariant tensor structures with $\e(p,z_1,z_3), \e(p,z_2,z_3)$, modulo the above linear relation.\footnote{In principle, we should do this for the 3d parity-even structures as well, using the linear relation from $\mathrm{Det}(v_i\.v_j)=0$. However, since we eventually evaluate all the structures in a certain frame, as described in section \ref{sec:Positive_matrices}, the answer is not affected. The purpose of removing the linear redundancy for the parity-odd structures at this level is to make sure there are no spurious poles in the final expression, and we did not encounter such an issue for the parity-even structures.}

\paragraph{3d analytic bound} The expressions for the functions $K_m(\tau_4)$ are given by
\be\label{eq:Km_def}
K_m(\tau_4) &= k_m(\tau_4)\,\G(\tau_4+7)\sqrt{\frac{\tau_4+3}{(\tau_4-1)(\tau_4+7)\G(2\tau_4+7)}},\qquad m=0,\ldots,4,\nn \\
k_4(\tau_4) &= \sqrt{\frac{\tau_4-1}{315}},\qquad k_3(\tau_4) = \frac{1}{3}\sqrt{\frac{7}{10(\tau_4+6)}},\qquad k_2(\tau_4) = \frac{14}{3\sqrt{5\tau_4(\tau_4+5)(\tau_4+6)}},\nn \\
k_1(\tau_4) &= 14\sqrt{\frac{5}{2\tau_4(\tau_4+1)(\tau_4+4)(\tau_4+5)(\tau_4+6)}},\nn \\
k_0(\tau_4) &= \frac{280\sqrt{2}}{\sqrt{\tau_4(\tau_4+1)(\tau_4+2)(\tau_4+3)(\tau_4+4)(\tau_4+5)(\tau_4+6)}}.
\ee

\paragraph{4d analytic bound} The expressions for the functions in \eqref{eq:4D_analytic_bound} are given by
\be\label{eq:fij_expr}
f^{(4)}_{11}(\tau_4)
&=
\frac{
\tau_4^4+16\tau_4^3+124\tau_4^2+480\tau_4+2880
}{4480},
\nn \\
f^{(4)}_{12}(\tau_4)
&=
\frac{
(\tau_4-2)(\tau_4+12)(\tau_4^2+8\tau_4+60)
}{
1120\sqrt{30}
},
\nn \\
f^{(4)}_{13}(\tau_4)
&=
\frac{
\tau_4(\tau_4-2)(\tau_4+12)(\tau_4+14)
}{
4480\sqrt{15}
},
\nn \\[6pt]
f^{(4)}_{21}(\tau_4)
&=
\frac{
(\tau_4-2)(\tau_4+10)(\tau_4^2+8\tau_4+60)
}{
448\sqrt{30}
},
\nn \\
f^{(4)}_{22}(\tau_4)
&=
\frac{
\tau_4^4+18\tau_4^3+116\tau_4^2+348\tau_4+2040
}{
3360
},
\nn \\
f^{(4)}_{23}(\tau_4)
&=
\frac{
(\tau_4-2)(\tau_4+14)(\tau_4^2+12\tau_4+60)
}{
6720\sqrt{2}
},
\nn \\[6pt]
f^{(4)}_{31}(\tau_4)
&=
\frac{
\tau_4(\tau_4-2)(\tau_4+8)(\tau_4+10)
}{
896\sqrt{15}
},
\nn \\
f^{(4)}_{32}(\tau_4)
&=
\frac{
(\tau_4-2)(\tau_4+8)(\tau_4^2+12\tau_4+60)
}{
3360\sqrt{2}
},
\nn \\
f^{(4)}_{33}(\tau_4)
&=
\frac{
\tau_4^4+24\tau_4^3+356\tau_4^2+2544\tau_4+6720
}{
13440
}.
\ee

The functions above come from the $\ell=4$ polarization. For other polarizations, we have
\be\label{eq:fl_expr}
f^{(3)}_{11} &= 2\sqrt{5}(\tau_4^2+8\tau_4+120),\quad f^{(3)}_{12} = 4\sqrt{6}(\tau_4-30),\quad f^{(3)}_{13} = -2\sqrt{3}\,\tau_4(\tau_4+12), \nn \\
f^{(3)}_{21} &= -\sqrt{10}(\tau_4-10)(\tau_4+18),\quad f^{(3)}_{22} = -4\sqrt{3}(\tau_4+70),\quad f^{(3)}_{23} = \sqrt{6}(\tau_4^2+12\tau_4+100), \nn \\
f^{(3)}_{31} &= -10\,\tau_4(\tau_4+8),\quad f^{(3)}_{32} = -4\sqrt{30}(\tau_4+10),\quad f^{(3)}_{33} = 2\sqrt{15}(\tau_4^2+12\tau_4+40), \nn \\
D_3(\tau_4) &= \frac{1280\,(\tau_4+3)^2(\tau_4+4)^2(\tau_4+5)^2(\tau_4+6)}{4^{\tau_4}(\tau_4-2)(\tau_4+7)}, \nn \\[6pt]
f^{(2)}_{11} &= \sqrt{30}(\tau_4^3+4\tau_4^2+300\tau_4-432),\quad f^{(2)}_{12} = -3(\tau_4^3+6\tau_4^2+464\tau_4-288), \nn \\
f^{(2)}_{13} &= -6\sqrt{2}\,\tau_4(\tau_4-2)(\tau_4+14), \nn \\
f^{(2)}_{21} &= \sqrt{30}(\tau_4-18)(\tau_4^2+22\tau_4-24),\quad f^{(2)}_{22} = -3(\tau_4^3+6\tau_4^2-544\tau_4+576), \nn \\
f^{(2)}_{23} &= -6\sqrt{2}\,\tau_4(\tau_4^2+12\tau_4+116), \nn \\
f^{(2)}_{31} &= -2\sqrt{30}\,\tau_4(\tau_4-6)(\tau_4+10),\quad f^{(2)}_{32} = 6(\tau_4^3+6\tau_4^2-40\tau_4+144), \nn \\
f^{(2)}_{33} &= 12\sqrt{2}\,\tau_4(\tau_4^2+12\tau_4+44), \nn \\
D_2(\tau_4) &= \frac{1105920\,(\tau_4-1)(\tau_4+3)^2(\tau_4+4)^2(\tau_4+5)(\tau_4+6)}{4^{\tau_4}(\tau_4-2)(\tau_4+7)}, \nn \\[6pt]
f^{(1)}_{11} &= 3\sqrt{10}\,(\tau_4-2),\quad f^{(1)}_{12} = -\sqrt{3}\,(5\tau_4-2),\quad f^{(1)}_{13} = 2\sqrt{6}\,(\tau_4+2), \nn \\
f^{(1)}_{21} &= 2\sqrt{30}\,(\tau_4-2),\quad f^{(1)}_{22} = -2(5\tau_4-2),\quad f^{(1)}_{23} = 4\sqrt{2}\,(\tau_4+2), \nn \\
D_1(\tau_4) &= \frac{30720\,(\tau_4-1)(\tau_4+3)^2(\tau_4+4)(\tau_4+5)(\tau_4+6)}{7\cdot 4^{\tau_4}\,\tau_4(\tau_4-2)(\tau_4+7)}, \nn \\[6pt]
f^{(0)}_{11} &= \sqrt{15}\,\tau_4(\tau_4-2),\quad f^{(0)}_{12} = -3\sqrt{2}\,(\tau_4-2)(\tau_4+2),\quad f^{(0)}_{13} = 6(\tau_4+2)(\tau_4+4), \nn \\
D_0(\tau_4) &= \frac{1105920\,(\tau_4-1)(\tau_4+1)(\tau_4+3)(\tau_4+4)(\tau_4+5)(\tau_4+6)}{7\cdot 4^{\tau_4}\,\tau_4(\tau_4-2)(\tau_4+7)},
\ee
and $f^{(1)}_{3j}=f^{(0)}_{2j}=f^{(0)}_{3j}=0$. Also note that $A_{2}^{(1)}=\frac{2}{\sqrt{3}}A_1^{(1)}$. As in \eqref{eq:4D_analytic_bound}, the first index $i=1,2,3$ corresponds to the $\SO(2)$ charge $0,\pm 1,\pm 2$ polarizations of the stress tensor. Since only the ratios $f^{(\ell)}_{ij}/\sqrt{D_\ell}$ enter the bounds, we have removed common factors. 

\section{ANEC bounds on $\frac{\l_{TT\cO_4}}{\sqrt{c_T}}$ for generic $\cO_4$ in 4d}\label{app:Comparisons_4D_withSDP}

The analytic bounds \eqref{eq:TTO4_analytic_bound_genericO4} and \eqref{eq:TTO4_analytic_bound_genericO4_lowerl} only use the special polarizations of $\cO_4$, and are therefore weaker than the full set of constraints from the positivity of the matrices $M^{(\cE)}_m$. In this appendix, we compute the exact region in the $(y_{4B},y_{4F},y_{4V})$-space allowed by $M^{(\cE)}_m\succeq 0$ for a generic spin-$4$ operator with fixed $\De_4$. For a given direction $\hat{y}$, we solve
\begin{align}\label{eq:4D_SDP_exact}
\text{maximize}&~r~\text{over $r$, $\frac{\vec \l_{TTT}}{c}$ and $\vec \l_{\cO_4 T \cO_4}$ such that} \nn \\
&~M^{(\cE)}_{m} \succeq 0 ,\quad m=0,1,2,3,4,\quad\text{with}\quad (y_{4B},y_{4F},y_{4V})=r\,\hat{y}.
\end{align}
Here, the coefficients $\frac{\vec \l_{TTT}}{c}$ and $\vec \l_{\cO_4T\cO_4}$ are the independent coefficients not fixed by the Ward identities given in \eqref{eq:OPE_ratios}, and we do not impose $M^{(\cE_4)}_m\succeq 0$, since we do not assume $\cO_4$ is the leading spin-$4$ operator for this problem. Since the allowed region is convex and symmetric under $y_4\to -y_4$, it is determined by the maximal value of $r$ in each direction. 

\begin{figure}[t!]
 \begin{minipage}[t]{0.41\linewidth}
        \centering
        \vspace{0pt}
        {\small \[
            \Delta_4=6.45
        \]}
        \vspace{-2mm}
        \includegraphics[width=\linewidth]{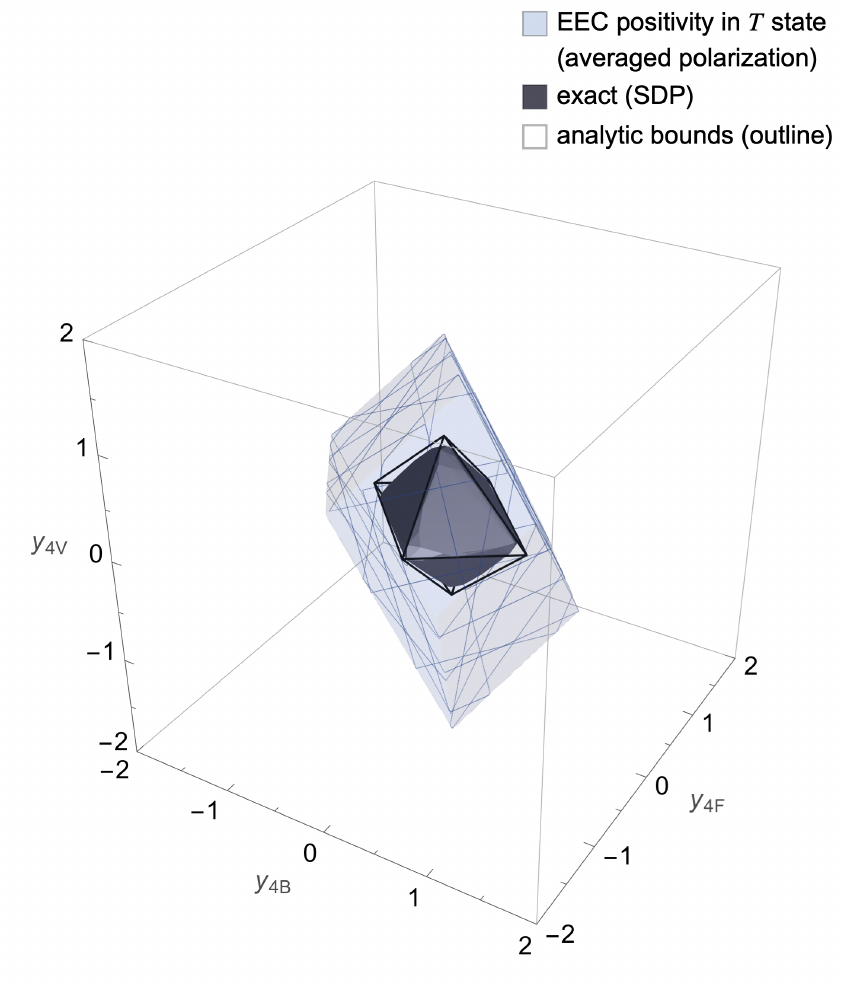}
    \end{minipage}
    \hspace{4mm}
    \begin{minipage}[t]{0.5\linewidth}
        \centering
        \vspace{0pt}
        {\small \[
          \Delta_4=36.15
        \]}
        \vspace{-2mm}
        \includegraphics[width=\linewidth]{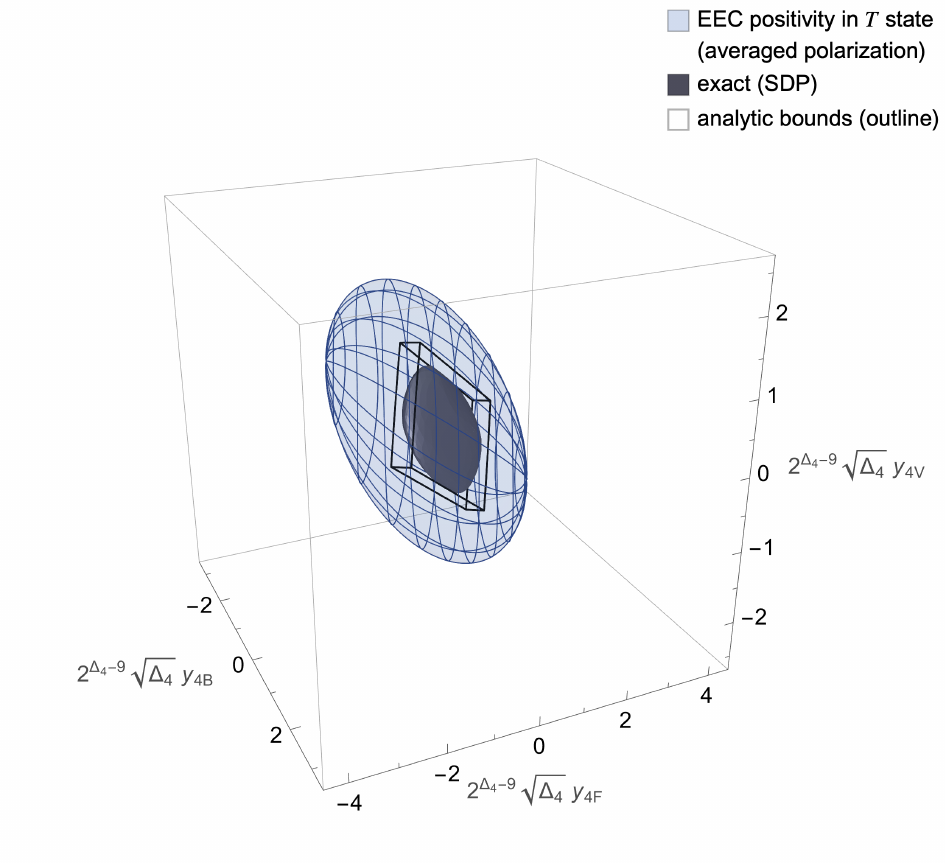}
    \end{minipage}
    \caption{The exact region allowed by the ANEC for a generic spin-$4$ operator (dark, opaque), obtained by solving \eqref{eq:4D_SDP_exact}, for $\De_4=6.45$ (left) and $\De_4=36.15$ (right). The black lines are the edges of the region allowed by the analytic bounds \eqref{eq:TTO4_analytic_bound_genericO4} and \eqref{eq:TTO4_analytic_bound_genericO4_lowerl}, i.e.\ the inner region of figure \ref{fig:Comparisons_4D}, and the outer, semi-transparent region is the bound of \cite{Belin:2026wkc}. The exact region is drawn as the convex hull of the boundary points found in $226$ directions and of their reflections through the origin.}
    \label{fig:Comparisons_4D_exact}
\end{figure}

\begin{figure}[t!]
    \centering
    {\small $\Delta_4=6.45$}\\[1mm]
    \includegraphics[width=\linewidth]{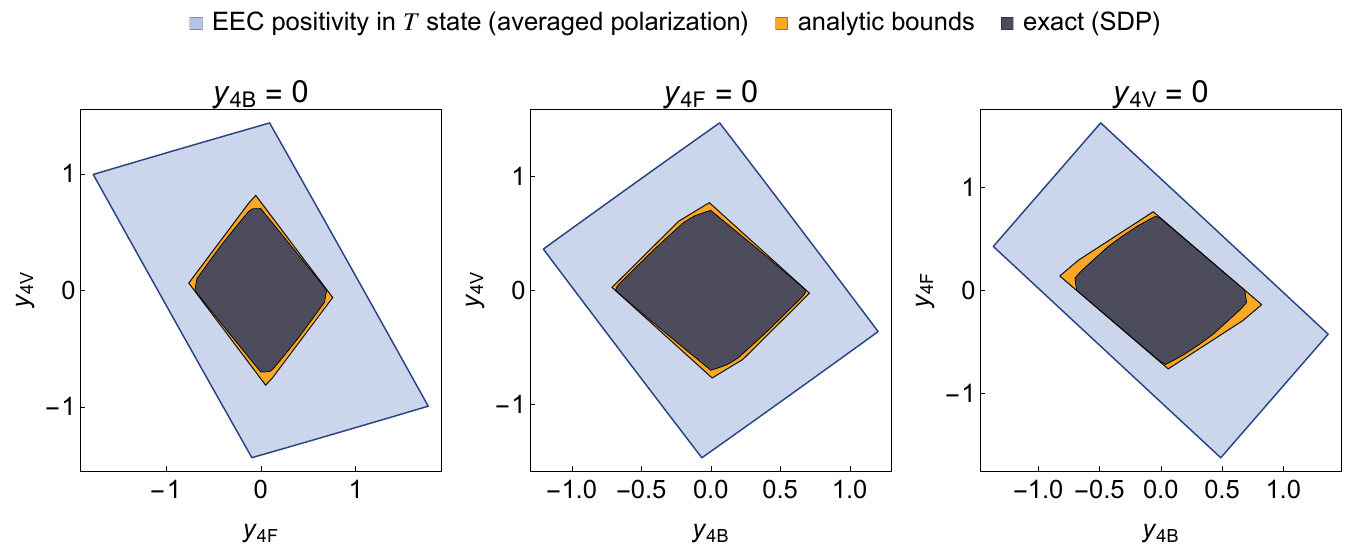}\\[4mm]
    {\small $\Delta_4=36.15$}\\[1mm]
    \includegraphics[width=\linewidth]{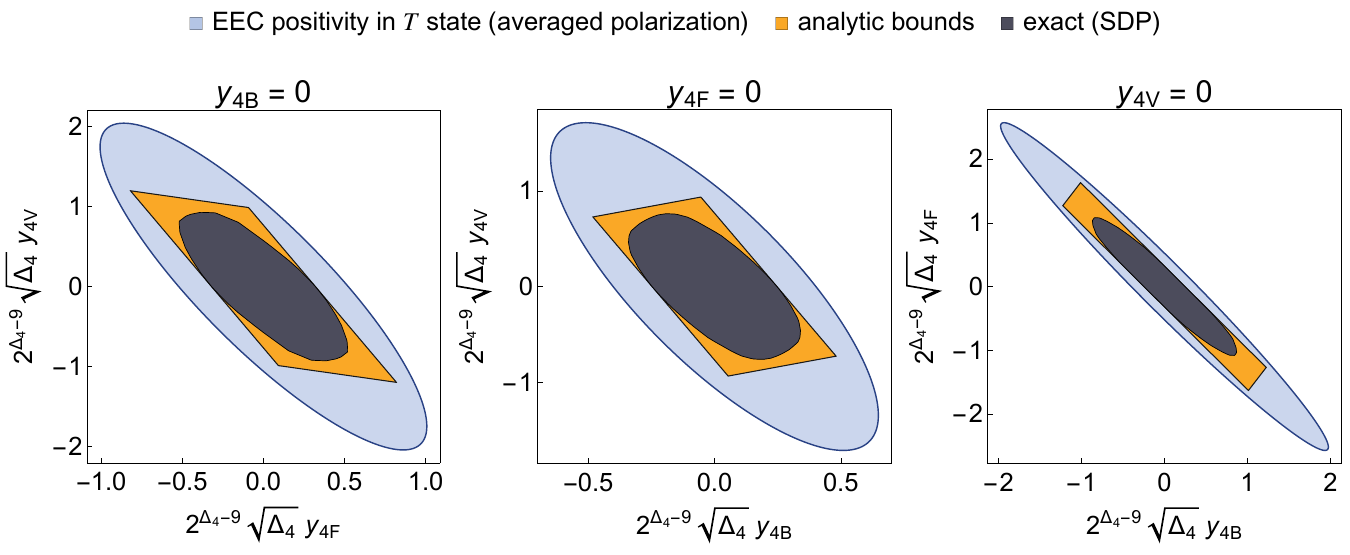}
    \caption{Sections of the regions in figure \ref{fig:Comparisons_4D_exact} with the planes $y_{4B}=0$, $y_{4F}=0$ and $y_{4V}=0$ (from left to right), for $\De_4=6.45$ (top) and $\De_4=36.15$ (bottom). Blue: the bound of \cite{Belin:2026wkc}. Orange: the analytic bounds \eqref{eq:TTO4_analytic_bound_genericO4} and \eqref{eq:TTO4_analytic_bound_genericO4_lowerl}. Dark: the exact region.}
    \label{fig:Sections_4D_exact}
\end{figure}

We solved \eqref{eq:4D_SDP_exact} using \texttt{SDPB} for $226$ directions, for the two values of $\De_4$ considered in figure \ref{fig:Comparisons_4D}. The result is shown in figure \ref{fig:Comparisons_4D_exact}, and figure \ref{fig:Sections_4D_exact} shows the sections of the three regions with the planes $y_{4B}=0$, $y_{4F}=0$ and $y_{4V}=0$. For $\De_4=6.45$ the exact region is close to the analytic one: its extent is smaller by at most $12\%$ in any of the sampled directions, and it has $85\%$ of the volume. On the other hand, for $\De_4=36.15$ the difference is larger: the extent is smaller by about $15\%$ in a typical direction and by up to a factor of $1.6$, and the volume is $54\%$ of that of the analytic region. We observe that for heavy operators, general polarizations of $\cO_4$ give a bigger improvement on the bounds on $\frac{\l_{TT\cO_4}}{\sqrt{c_T}}$ over the special ones.

\clearpage

\bibliographystyle{JHEP}
\bibliography{refs}

\end{document}